\documentclass[a4paper,USenglish,cleveref,autoref,thm-restate]{lipics-v2021}
\hideLIPIcs

\title{Linear Configuration Support for Additive-One Bin Packing}
\titlerunning{Linear Configuration Support for Additive-One Bin Packing}

\author{Klaus Jansen}{Kiel University, Germany}{kj@informatik.uni-kiel.de}{https://orcid.org/0000-0001-8358-6796}{}
\author{Felix Ohnesorge}{Kiel University, Germany}{foh@informatik.uni-kiel.de}{https://orcid.org/0009-0003-8023-3380}{}
\author{Lis Pirotton}{Kiel University, Germany}{lpi@informatik.uni-kiel.de}{https://orcid.org/0009-0001-4984-3696}{}
\authorrunning{K. Jansen, F. Ohnesorge and L. Pirotton}
\Copyright{Klaus Jansen, Felix Ohnesorge and Lis Pirotton}



\funding{Funded by the Deutsche Forschungsgemeinschaft (DFG, German Research Foundation) -- Project number 453769249.}

\usepackage{mathtools}
\usepackage{xspace}
\usepackage{booktabs}
\usepackage{tikz}
\usetikzlibrary{arrows.meta,positioning,decorations.pathreplacing,calc,patterns}
\usepackage{todonotes}

\newcommand{\vect}[1]{\boldsymbol{#1}}           
\newcommand{\vs}{\vect{s}}
\newcommand{\va}{\vect{a}}
\newcommand{\vc}{\vect{c}}
\newcommand{\vq}{\vect{q}}
\newcommand{\vx}{\vect{x}}
\newcommand{\vy}{\vect{y}}
\newcommand{\vv}{\vect{v}}
\newcommand{\vw}{\vect{w}}
\newcommand{\vu}{\vect{u}}
\newcommand{\vlambda}{\vect{\lambda}}
\newcommand{\vf}{\vect{f}}
\newcommand{\ve}{\vect{e}}
\newcommand{\vz}{\vect{z}}
\newcommand{\vC}{\vect{C}}

\newcommand{\vE}{\vect{E}}
\newcommand{\vdelta}{\vect{\delta}}
\newcommand{\vkappa}{\vect{\kappa}}

\newcommand{\vzero}{\vect{0}}
\newcommand{\vone}{\vect{1}}
\newcommand{\ctilde}{\tilde{\vect{c}}}               

\newcommand{\Z}{\mathbb{Z}}
\newcommand{\R}{\mathbb{R}}
\newcommand{\E}{\mathbb{E}}
\newcommand{\Oh}{O}
\newcommand{\OPT}{\mathrm{OPT}}
\newcommand{\abs}[1]{\lvert #1\rvert}
\newcommand{\norm}[1]{\lVert #1\rVert}
\newcommand{\floor}[1]{\lfloor #1\rfloor}
\newcommand{\ceil}[1]{\lceil #1\rceil}
\newcommand{\Floor}[1]{\left\lfloor #1\right\rfloor}
\newcommand{\Ceil}[1]{\left\lceil #1\right\rceil}
\newcommand{\symdiff}{\mathbin{\triangle}}
\newcommand{\tp}{^{\intercal}}
\DeclareMathOperator{\spn}{span}
\DeclareMathOperator{\vol}{vol}
\newcommand{\calN}{\mathcal{N}}                   
\newcommand{\calG}{\mathcal{G}}
\newcommand{\calL}{\mathcal{L}}
\newcommand{\calZ}{\mathcal{Z}}
\newcommand{\lab}{\operatorname{label}}              
\newcommand{\sig}{\operatorname{sig}}
\newcommand{\bit}[2]{b_{#1,#2}}                   
\newcommand{\Tthr}{33}                            

\newcommand{\binpacking}{\textsc{Bin Packing}\xspace}
\newcommand{\cuttingstock}{\textsc{Cutting Stock}\xspace}
\newcommand{\pointincone}{\textsc{Point in Cone}\xspace}

\definecolor{blue}{HTML}{648FFF}
\definecolor{red}{HTML}{DC267F}
\definecolor{yellow}{HTML}{FFB000}
\colorlet{cbasis}{blue}
\colorlet{cremove}{red}
\colorlet{cdouble}{blue}
\colorlet{ctempl}{yellow}
\colorlet{cgray}{gray}
\colorlet{cdepthA}{black!20}
\colorlet{cdepthB}{blue}
\colorlet{cdepthC}{red}
\colorlet{cdepthD}{yellow}

\nolinenumbers

\begin{document}

\maketitle

\begin{abstract}
  In the \binpacking problem, we are given $d$ distinct item sizes and their multiplicities. The goal is to distribute these items to the minimum number of bins of common capacity. A configuration is a vector that describes which items fit into a single bin.
  The support of \binpacking is the number of distinct bin configurations it uses.
  While optimal packings can require $2^{\Omega(d)}$ configurations [Jansen, Pirotton, Tutas, ESA '25], we prove that allowing a single additional bin reduces the required support to linear in $d$:
  every instance with $d \geq 1$ arbitrary real item sizes in $(0,1]$ admits a packing into at most $\OPT+1$ bins of size $1$ with at most $33(d+1)+1 = \Oh(d)$ distinct nonempty configurations.
\end{abstract}

\section{Introduction}
\label{sec:intro}

The \binpacking problem is a classic optimization problem with many applications.

\begin{definition}[\binpacking]
  \label{def:binpacking}
  Given $d \in \Z_{\geq 1}$ item types with pairwise distinct sizes $\vs = (s_1, \ldots, s_d) \in (0,1]^d$ and multiplicities $\va = (a_1, \ldots, a_d) \in \Z_{\geq 0}^d$,
  the \binpacking problem asks to find the minimum number of bins of size $1$ to pack all items.
\end{definition}

The \binpacking problem is also known as the (one-dimensional) \cuttingstock problem, and its study goes back to the classical paper by Gilmore and Gomory~\cite{GilmoreG61}.
A \emph{configuration} is a nonzero vector $\vc \in \Z_{\geq 0}^d$ satisfying $\vs\tp \vc \leq 1$.
A \emph{packing} $x$ assigns a non-negative integer multiplicity $x_{\vc}$ to each configuration $\vc$ so that
\[
  \sum_{\vc} x_{\vc}\, \vc = \va .
\]
Its \emph{bin count} is $\sum_{\vc} x_{\vc}$, and its \emph{support} $n$ is the number of configurations $\vc$ with $x_{\vc} > 0$.
We write $\OPT$ for the minimum bin count over all valid packings.

In this paper we prove that relaxing the bin budget by just one bin collapses the worst-case configuration support from exponential to linear in $d$, even when item sizes are arbitrary real numbers in $(0,1]$.

\subsection*{Related Work}

Configuration formulations represent a bin packing compactly by listing each distinct configuration once together with its multiplicity~\cite{DelormeIM16}.
In the high-multiplicity setting, where the multiplicities $\va$ are encoded in binary and the sizes $\vs$ are rational, Goemans and Rothvoss~\cite{GoemansR20} gave an XP algorithm with running time $\abs{I}^{2^{\Oh(d)}}$, where $\abs{I}$ denotes the encoding length of the instance, and Jansen and Klein~\cite{JansenK20} refined this to $\abs{V}^{2^{\Oh(d)}} \abs{I}^{\Oh(1)}$, where $V$ is the vertex set of the integer hull of the configuration polytope.
Fixed-parameter tractability in $d$ was recently resolved by Koana and Kumabe~\cite{KoanaK26} with a $2^{2^{\Oh(d \log (d+1))}} \abs{I}^{\Oh(1)}$-time decision algorithm, and Jansen, Ohnesorge, and Schumacher~\cite{JansenOS26} achieved running time $2^{2^{\Oh(d)}} \abs{I}^{\Oh(1)}$ for exact integer cone optimization with a single generator type, which generalizes high-multiplicity \binpacking by allowing an arbitrary rational generator polytope and a convex cost per generator.
Jansen, Ohnesorge, and Pirotton~\cite{JansenOP26} proved that, under the Exponential Time Hypothesis (ETH), no $2^{2^{o(d)}} \abs{I}^{\Oh(1)}$-time algorithm exists for exact high-multiplicity \binpacking.
For deterministic algorithms, the same lower bound follows from the weaker assumption $\mathrm{NP} \not\subseteq \mathrm{SUBEXP}$~\cite[Remark~2]{JansenOS26}, which may hold even if ETH fails.

On the structural side, Eisenbrand and Shmonin~\cite{EisenbrandS06} proved that every optimal packing can be replaced by one of support at most $2^d$.
General support bounds for non-negative integer optima by Aliev, De Loera, Eisenbrand, Oertel, and Weismantel~\cite{AlievDEOW18} depend on the largest entry of the constraint matrix, which for \binpacking can grow as $1/\min_i s_i$ and is therefore unbounded in terms of $d$ alone.
In fact, Jansen, Pirotton, and Tutas~\cite{JansenPT25} constructed instances for which \emph{every} optimal packing requires support $2^{\Omega(d)}$.
Thus, the exponential lower bound on optimal support is unconditional, and our main result shows that allowing one additional bin yields a sharp separation between $\OPT$ and $\OPT+1$.

Allowing additive slack in the bin count has a rich algorithmic history.
For unary item lists, Karmarkar and Karp~\cite{KarmarkarK82} gave a polynomial-time algorithm using $\OPT + \Oh(\log^2(\OPT+1))$ bins, and Hoberg and Rothvoss~\cite{HobergR17} improved the additive gap to $\Oh(\log(\OPT+1))$ using discrepancy techniques building on Eisenbrand, P\'alv\"olgyi, and Rothvoss~\cite{EisenbrandPR13}.
Conversely, Doron-Arad~\cite{DoronArad26} proved that achieving an additive $o(\log^* \OPT)$ approximation in polynomial time is NP-hard even when all sizes are close to $1/3$, ruling out polynomial-time $\OPT+1$ algorithms for unrestricted $d$ unless $\mathrm{P} = \mathrm{NP}$.
For parameterized high-multiplicity instances, Jansen and Solis-Oba~\cite{JansenS11} gave a $2^{2^{\Oh(d)}} \abs{I}^{\Oh(1)}$-time $\OPT+1$ algorithm, before exact \binpacking was known to be Fixed-Parameter Tractable (FPT).

Finally, we note that an additive relaxation of this kind does not make general integer cone problems easier, since our result exploits that the configurations form a knapsack polytope.
In \pointincone with a bounded generator budget $B$, one asks whether a target $\vect{b} \in \Z^{D}$ can be written as $\sum_{\vv \in P \cap \Z^{D}} \lambda_{\vv} \vv$ with $\lambda_{\vv} \in \Z_{\geq 0}$ and $\sum_{\vv} \lambda_{\vv} \leq B$, where $P \subseteq \R^{D}$ is a given polytope.
In the hardness reduction of Kowalik, Lassota, Majewski, Pilipczuk, and Soko{\l}owski~\cite[Section~3]{KowalikLMPS24}, yes-instances admit representations with at most $B = 2\tau$ generators, where $\tau$ is the target value of the underlying \textsc{Subset Sum with Multiplicities} instance, whereas no-instances admit no non-negative integer representation at all.
Allowing $B+1$ generators therefore does not affect the decision problem, leaving the doubly exponential lower bound intact.

\subsection*{Our Contribution}

Our main result shows that a single additional bin suffices to obtain packings whose support is linear in the number of item types.

\begin{theorem}
  \label{thm:main}
  Every \binpacking instance with $d \geq 1$ distinct item sizes admits a packing $x$ into at most $\OPT + 1$ bins with at most $33(d+1)+1 = \Oh(d)$ distinct nonempty configurations.
\end{theorem}

The bound is tight up to the constant factor:
if all item sizes are larger than $1/2$ and all multiplicities are positive, then every bin contains exactly one item, and thus every packing, regardless of its bin count, uses exactly $d$ distinct configurations.

We now briefly describe the key components of our proof.

We start with an optimal packing $x^\star$ and reduce its support step by step.
As long as the current packing $x$ has support $n > \Tthr(d+1)$, we perform an \emph{exchange}, which produces a packing $\hat{x}$ with fewer than $n - (d+1)/2$ distinct configurations and at most the same number of bins.
During an exchange, items of total size at most $16(d+1)^2/n^2$ are set aside.
Over all exchanges, these items have total size less than $1$ and therefore fit into one additional bin (\autoref{sec:exchange}).

An exchange is defined by two sets $S$ and $U$: it removes all bins of the configurations in $S \setminus U$ and doubles the configurations in $U \setminus S$.
We choose $S$ and $U$ so that repacking at most one bin from each basis class suffices to meet the bound on the total size set aside in each exchange (\autoref{sec:basis}).

\section{Preliminaries}
\label{sec:prelim}

We collect the notation and auxiliary results used in the proof.

For $n \in \Z_{\geq 1}$, we define $[n] \coloneqq \{1, 2, \ldots, n\}$.
All logarithms are to base two, and $e$ denotes Euler's number.
Vectors are written in boldface.
For a vector $\vx \in \R^n$, we denote its components by $x_1, x_2, \ldots, x_n$, and operations like $\floor{\vx}$ are taken componentwise.
We also use a convenient notation for vectors: if $\vx = (x_1, \ldots, x_n) \in \R^n$ and $a \in \R$, then $(\vx, a)$ denotes the vector $(x_1, \ldots, x_n, a)$.
Inequalities between vectors hold componentwise, $\vzero$ and $\vone$ denote the all-zeros and the all-ones vector, and $\ve_j$ denotes the $j$-th unit vector; the dimension will be clear from the context.
For a matrix $A$ with $n$ columns and a set $I \subseteq [n]$, we denote by $A_I$ the submatrix of $A$ that consists of the columns with index in $I$.
For two sets $S$ and $U$, we denote by $S \symdiff U \coloneqq (S \setminus U) \cup (U \setminus S)$ their symmetric difference.

Our proof works with vectors that span a subspace of $\R^{d+1}$, which need not be the whole space.
The following standard fact allows us to treat an $r$-dimensional subspace like $\R^r$ by restricting the vectors to $r$ suitable coordinates.

\begin{lemma}[Coordinate projection]
  \label{lem:projection}
  Let $W \subseteq \R^m$ be a linear subspace of dimension $r \geq 1$.
  Then there exists a set $R \subseteq [m]$ of $r$ coordinate indices such that the projection $\pi_R \colon W \to \R^r$, $\vw \mapsto (w_i)_{i \in R}$, onto these coordinates is an isomorphism.
\end{lemma}

\begin{proof}
  Let $A \in \R^{m \times r}$ be a matrix whose columns form a basis of $W$.
  Since $A$ has rank $r$, it has $r$ linearly independent rows.
  Let $R \subseteq [m]$ be the index set of such rows, and let $A' \in \R^{r \times r}$ be the invertible matrix formed by them.
  Every $\vw \in W$ can be written uniquely as $\vw = A \vy$ with $\vy \in \R^r$, and then $\pi_R(\vw) = A' \vy$.
  Hence, $\pi_R$ is the composition of the two isomorphisms $\vw \mapsto \vy$ and $\vy \mapsto A' \vy$.
\end{proof}

The second fact concerns a basis that is selected from a finite set of vectors such that the absolute value of its determinant is maximum.
By Cramer's rule, every other vector of the set then has coordinates of absolute value at most $1$ with respect to this basis; this is the principle behind maximum-volume submatrices, see, e.g.,~\cite{GoreinovTZ97}.
We need the following slightly more general statement and include its short proof.

\begin{lemma}[Maximum-determinant basis]
  \label{lem:maxdet}
  Let $\vu_1, \ldots, \vu_n \in \R^r$ be vectors that span $\R^r$, numbered such that
  \[
    \abs{\det(\vu_1, \ldots, \vu_r)} \geq \abs{\det(\vu_{\ell_1}, \ldots, \vu_{\ell_r})} \qquad \text{for all } \ell_1, \ldots, \ell_r \in [n].
  \]
  Then $\vu_1, \ldots, \vu_r$ form a basis of $\R^r$.
  Moreover, let $\vlambda_\ell \in \R^r$ be the coordinate vector of $\vu_\ell$ with respect to this basis, i.e., $\vu_\ell = \sum_{j=1}^{r} \lambda_{\ell j} \vu_j$ for $\ell \in [n]$.
  Then every $r \times r$ submatrix of the matrix $(\vlambda_1, \ldots, \vlambda_n) \in \R^{r \times n}$ has a determinant of absolute value at most $1$.
\end{lemma}

\begin{proof}
  Since the vectors span $\R^r$, some $r$ of them are linearly independent and thus have a nonzero determinant.
  Hence, the matrix $B \coloneqq (\vu_1, \ldots, \vu_r)$ satisfies $\det(B) \neq 0$, its columns form a basis, and $\vlambda_\ell = B^{-1} \vu_\ell$ for all $\ell \in [n]$.
  For indices $\ell_1, \ldots, \ell_r \in [n]$ we obtain $(\vlambda_{\ell_1}, \ldots, \vlambda_{\ell_r}) = B^{-1} (\vu_{\ell_1}, \ldots, \vu_{\ell_r})$ and therefore
  \[
    \abs{\det(\vlambda_{\ell_1}, \ldots, \vlambda_{\ell_r})} = \frac{\abs{\det(\vu_{\ell_1}, \ldots, \vu_{\ell_r})}}{\abs{\det(B)}} \leq 1 . \qedhere
  \]
\end{proof}

We use the following assignment lemma for requests and slots ordered by rank.

\begin{lemma}[Staircase assignment]
  \label{lem:staircase}
  Consider a finite set of requests and a finite set of slots, and let every request and every slot have a rank in $\{0, 1, \ldots, d\}$.
  Suppose that for every $k \in \{0, 1, \ldots, d\}$ the number of requests of rank at most $k$ is at most the number of slots of rank at most $k$.
  Then every request can be assigned a slot of at most its own rank such that distinct requests are assigned distinct slots.
\end{lemma}

\begin{proof}
  We process the requests in order of non-decreasing rank and assign to each request an arbitrary slot of at most its own rank that has not been assigned yet.
  Such a slot always exists:
  when a request of rank $k$ is processed, all previously processed requests have rank at most $k$, so strictly fewer than all requests of rank at most $k$ have been processed.
  By assumption, they occupy strictly fewer slots than there are slots of rank at most $k$.
\end{proof}

The pigeonhole principle will provide us with a large family of subsets of a ground set, and we need two members of this family that differ in many elements.
For this we use a classical theorem of Kleitman~\cite{Kleitman66}, which confirmed a conjecture of Erd\H{o}s; modern proofs can be found in~\cite{Frankl17,HuangKP20}.
We use the formulation of~\cite[Theorem~1.1]{HuangKP20} for even diameters, stated for sets instead of their characteristic vectors.

\begin{proposition}[Kleitman's theorem~\cite{Kleitman66}]
  \label{prop:kleitman}
  Let $\calN$ be a finite set and let $k \in \Z_{\geq 0}$ with $2k < \abs{\calN}$.
  If $\calG$ is a family of subsets of $\calN$ such that $\abs{S \symdiff U} \leq 2k$ for all $S, U \in \calG$, then
  \[
    \abs{\calG} \leq \sum_{i=0}^{k} \binom{\abs{\calN}}{i} .
  \]
\end{proposition}

We use Kleitman's theorem in its contrapositive form: a family with more than $\sum_{i=0}^{k} \binom{\abs{\calN}}{i}$ members contains two sets whose symmetric difference has more than $2k$ elements.

\section{Reducing the Support by Repeated Exchanges}
\label{sec:exchange}

Start with an optimal packing $x^\star$ of the instance, which uses $\OPT$ bins.
Our strategy is to repeatedly reduce the number of distinct configurations by performing local \emph{exchanges}:
each exchange eliminates all copies of a chosen subset of configurations, adjusts the multiplicities of other configurations, and repacks the affected items into at most the same number of bins, except for a tiny set of items that we set aside.

\begin{restatable}[One exchange]{lemma}{exchangelemma}
  \label{lem:exchange}
  Let $\vs \in (0,1]^d$ be the sizes of $d \geq 1$ item types, let $\va \in \Z_{\geq 0}^d$, and consider a packing $x$ of $\va$ into $m$ bins using $n > \Tthr(d+1)$ distinct configurations.
  Let $t \coloneqq n/(d+1)$.
  Then there is a vector $\va' \in \Z_{\geq 0}^d$ with $\va' \leq \va$ and $\vs\tp(\va - \va') \leq 16/t^2$ such that $\va'$ admits a packing $\hat{x}$ into at most $m$ bins with fewer than $n - (d+1)/2$ distinct configurations.
\end{restatable}

In other words, after setting aside items of total size at most $16/t^2$, the remaining items can be packed into at most the same number of bins using fewer than $n - (d+1)/2$ distinct configurations.
We prove \autoref{lem:exchange} in \cref{sec:basis,sec:slots,sec:pair,sec:together}.
Once it is established, \autoref{thm:main} follows by iterating the exchange until the support drops to at most $\Tthr(d+1)$.

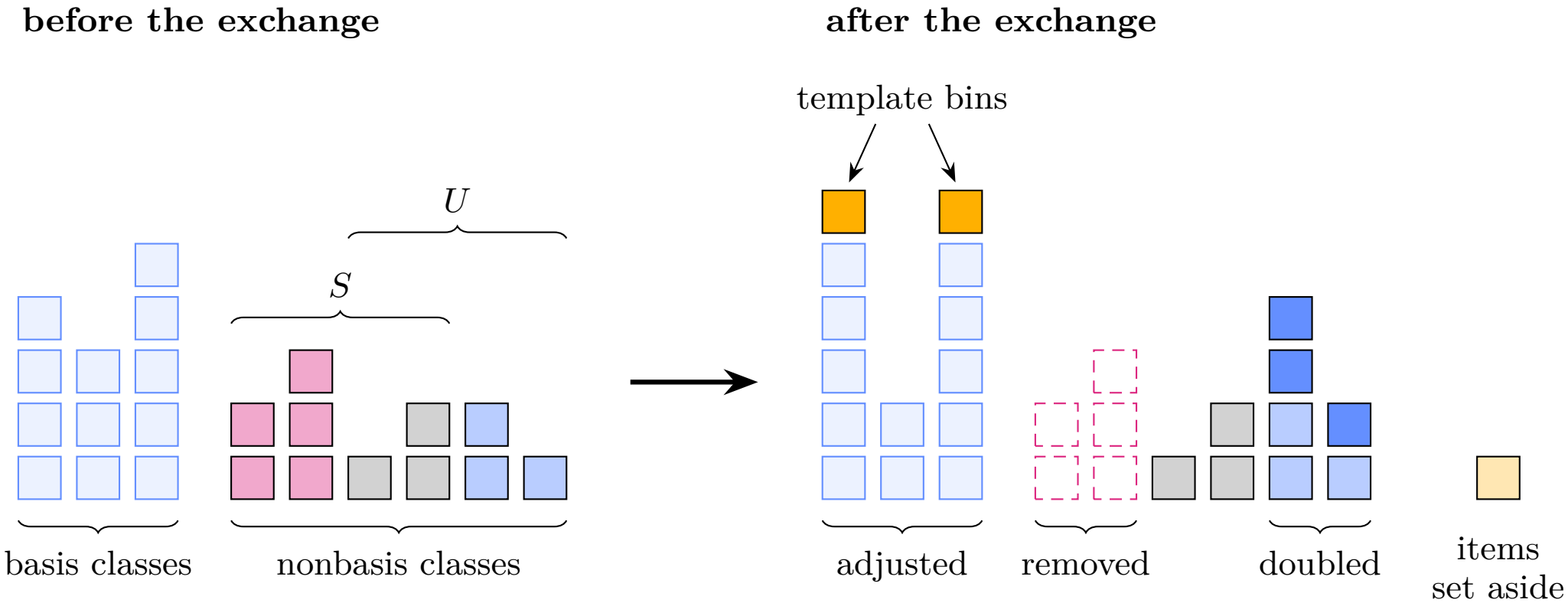
\begin{figure}[t]
  \centering
  \begin{tikzpicture}[x=0.46cm,y=0.46cm,>=Stealth,font=\footnotesize]
    \begin{scope}
      \foreach \x/\h in {0/4,1.1/3,2.2/5} {
          \foreach \k in {1,...,\h} { \draw[draw=cbasis,fill=cbasis!12] (\x,\k-1) rectangle ++(0.8,0.8); }
        }
      \foreach \x/\h in {4/2,5.1/3} {
          \foreach \k in {1,...,\h} { \draw[fill=cremove!40] (\x,\k-1) rectangle ++(0.8,0.8); }
        }
      \foreach \x/\h in {6.2/1,7.3/2} {
          \foreach \k in {1,...,\h} { \draw[fill=cgray!35] (\x,\k-1) rectangle ++(0.8,0.8); }
        }
      \foreach \x/\h in {8.4/2,9.5/1} {
          \foreach \k in {1,...,\h} { \draw[fill=cdouble!45] (\x,\k-1) rectangle ++(0.8,0.8); }
        }
      \draw[decorate,decoration={brace,amplitude=3pt,mirror}] (0,-0.4) -- (3.0,-0.4) node[midway,below=4pt] {basis classes};
      \draw[decorate,decoration={brace,amplitude=3pt,mirror}] (4,-0.4) -- (10.3,-0.4) node[midway,below=4pt] {nonbasis classes};
      \draw[decorate,decoration={brace,amplitude=3pt}] (4,3.3) -- (8.1,3.3) node[midway,above=3pt] {$S$};
      \draw[decorate,decoration={brace,amplitude=3pt}] (6.2,4.9) -- (10.3,4.9) node[midway,above=3pt] {$U$};
      \node[anchor=south west] at (-0.2,8.4) {\textbf{before the exchange}};
    \end{scope}
    \draw[->,very thick] (11.5,2.2) -- (13.9,2.2);
    \begin{scope}[xshift=6.95cm]
      \foreach \x/\h in {0/5,1.1/2,2.2/5} {
          \foreach \k in {1,...,\h} { \draw[draw=cbasis,fill=cbasis!12] (\x,\k-1) rectangle ++(0.8,0.8); }
        }
      \draw[fill=ctempl] (0,5) rectangle ++(0.8,0.8);
      \draw[fill=ctempl] (2.2,5) rectangle ++(0.8,0.8);
      \node (tl) at (1.5,7.5) {template bins};
      \draw[->] (1.0,7.05) -- (0.5,5.95);
      \draw[->] (2.0,7.05) -- (2.5,5.95);
      \foreach \x/\h in {4/2,5.1/3} {
          \foreach \k in {1,...,\h} { \draw[densely dashed,cremove] (\x,\k-1) rectangle ++(0.8,0.8); }
        }
      \foreach \x/\h in {6.2/1,7.3/2} {
          \foreach \k in {1,...,\h} { \draw[fill=cgray!35] (\x,\k-1) rectangle ++(0.8,0.8); }
        }
      \foreach \x/\h in {8.4/2,9.5/1} {
          \foreach \k in {1,...,\h} { \draw[fill=cdouble!45] (\x,\k-1) rectangle ++(0.8,0.8); }
        }
      \foreach \k in {3,4} { \draw[fill=cdouble] (8.4,\k-1) rectangle ++(0.8,0.8); }
      \draw[fill=cdouble] (9.5,1) rectangle ++(0.8,0.8);
      \draw[decorate,decoration={brace,amplitude=3pt,mirror}] (0,-0.4) -- (3.0,-0.4) node[midway,below=4pt] {adjusted};
      \draw[decorate,decoration={brace,amplitude=3pt,mirror}] (4,-0.4) -- (5.9,-0.4) node[midway,below=4pt] {removed};
      \draw[decorate,decoration={brace,amplitude=3pt,mirror}] (8.4,-0.4) -- (10.3,-0.4) node[midway,below=4pt] {doubled};
      \node[anchor=south west] at (-0.2,8.4) {\textbf{after the exchange}};
      \draw[fill=ctempl!30] (12.3,0) rectangle ++(0.8,0.8);
      \node[anchor=north,align=center] at (12.7,-0.45) {items\\set aside};
    \end{scope}
  \end{tikzpicture}
  \caption{One exchange (schematic).
    Every column is a class, i.e., the set of all bins with the same configuration, and every square is a bin.
    The exchange is defined by two sets $S$ and $U$ of nonbasis classes.
    The classes in $S \setminus U$ are removed, the classes in $U \setminus S$ are doubled, the classes in $S \cap U$ (gray) are not changed, and the multiplicities of the basis classes are adjusted such that the number of bins is unchanged.
    One bin of some of the basis classes (a template bin, yellow) is repacked to correct the item counts, and a few small items are set aside (symbolized by the square on the right).}
  \label{fig:exchange}
\end{figure}

\begin{proof}[Proof of \autoref{thm:main}, assuming \autoref{lem:exchange}]
  Consider a \binpacking instance with sizes $\vs$ and multiplicities $\va$.
  We maintain a vector $\va^{\star} \leq \va$ and a packing $x$ of $\va^{\star}$ into at most $\OPT$ bins, while the remaining items, counted by $\va - \va^{\star}$, are set aside.
  Initially, $x = x^\star$ and $\va^{\star} = \va$.
  While the current packing $x$ has support $n > \Tthr(d+1)$, we apply \autoref{lem:exchange} to $x$ and replace $x$ and $\va^{\star}$ by the resulting packing $\hat{x}$ and the vector of items it packs.

  Since each exchange strictly decreases the support $n$ by more than $(d + 1)/2$, the process terminates after finitely many steps with a packing $x$ using at most $\OPT$ bins and at most $\Tthr(d + 1)$ distinct configurations.

  To bound the total size of all items set aside, we count the exchanges backwards from the last one.
  Each exchange reduces the normalized support $t = n/(d+1)$ by more than $1/2$, and the last exchange starts with $t > \Tthr$.
  Thus, the exchange that is performed $k$ steps before the last one starts with $t > \Tthr + k/2$ and sets aside items of total size less than $16/(\Tthr + k/2)^2$.
  The total size of all items set aside is therefore less than
  \[
    \sum_{k \geq 0} \frac{16}{(\Tthr + k/2)^{2}}
    \leq \frac{16}{\Tthr^{2}} + \int_{0}^{\infty} \frac{16}{(\Tthr + z/2)^{2}} \,\mathrm{d}z
    = \frac{16}{\Tthr^{2}} + \frac{32}{\Tthr}
    < 1 .
  \]
  Hence, all items set aside fit together into a single additional bin, which is only needed if at least one item was set aside.
  Adding this bin to $x$ when needed gives a packing of $\va$ into at most $\OPT + 1$ bins that uses at most $\Tthr(d+1) + 1$ distinct configurations.
\end{proof}
\subparagraph*{Outline of the proof of \autoref{lem:exchange}.}
\autoref{fig:exchange} illustrates one exchange.
We group the bins of the given packing $x$ into \emph{classes} of bins with the same configuration.
In \autoref{sec:basis} we select a few \emph{basis classes}, call the remaining classes \emph{nonbasis classes}, and show how two sets $S$ and $U$ of nonbasis classes define an exchange:
all bins of the classes in $S \setminus U$ are removed, the classes in $U \setminus S$ are doubled, and the multiplicities of the basis classes are changed such that the number of bins stays the same and the item counts are almost correct.
For every item type, the resulting packing $x'$ contains a few items too many or too few.
This imbalance is repaired by repacking one bin of some of the basis classes, the \emph{template bins}.

\subsection{Exchanging Classes of Bins}
\label{sec:basis}

Throughout \cref{sec:basis,sec:slots,sec:pair,sec:together}, we fix item sizes $\vs \in (0,1]^d$, a vector $\va \in \Z_{\geq 0}^d$, and a packing $x$ of $\va$ into $m$ bins using $n > \Tthr(d+1)$ distinct configurations, as in \autoref{lem:exchange}. We number its distinct configurations $\vc_1, \ldots, \vc_n$.
For $\ell \in [n]$, write $x_\ell \coloneqq x_{\vc_\ell} \geq 1$ for the multiplicity of $\vc_\ell$.
We call the set of the $x_\ell$ bins with configuration $\vc_\ell$ the \emph{class}~$\ell$.
In this subsection we describe how whole classes of bins can be exchanged for bins of a few selected classes.

To keep track of the items and of the number of bins simultaneously, we append a $1$ to every configuration and define
\[
  \ctilde_\ell \coloneqq (\vc_\ell, 1) \in \Z_{\geq 0}^{d+1}
  \qquad\text{and}\qquad
  \vv_\ell \coloneqq x_\ell \, \ctilde_\ell \in \Z_{\geq 0}^{d+1}
  \qquad\text{for } \ell \in [n].
\]
We call $\vv_\ell$ the \emph{class vector} of class $\ell$.
Its first $d$ components count the items of each type that are packed in the bins of class $\ell$, and its last component is the number of these bins.
In particular, $\sum_{\ell=1}^{n} \vv_\ell = (\va, m)$.

Let $W \coloneqq \spn\{\vv_1, \ldots, \vv_n\} \subseteq \R^{d+1}$ be the subspace spanned by the class vectors and let $r \coloneqq \dim W$.
Since the class vectors are nonzero vectors in $\R^{d+1}$, we have $1 \leq r \leq d+1 < n$.
We now select $r$ classes whose class vectors form a basis of $W$ with maximum determinant.
Since $W$ can be a proper subspace of $\R^{d+1}$, the determinant of $r$ vectors of $W$ is not defined directly.
We therefore apply \autoref{lem:projection}:
there exists a set $R \subseteq [d+1]$ of $r$ coordinate indices such that the projection $\pi_R \colon W \to \R^r$ onto these coordinates is an isomorphism.
Consequently, the projected class vectors $\pi_R(\vv_1), \ldots, \pi_R(\vv_n)$ span $\R^r$, and $r$ class vectors form a basis of $W$ if and only if their projections form a basis of $\R^r$.
Among all choices of $r$ classes $\ell_1, \ldots, \ell_r \in [n]$, we select one for which
\[
  \abs{\det\bigl(\pi_R(\vv_{\ell_1}), \ldots, \pi_R(\vv_{\ell_r})\bigr)}
\]
is maximal.
The maximum is positive because the projected class vectors span $\R^r$; in particular, the selected classes are pairwise distinct.
The selection does not depend on the choice of $R$: for another set of $r$ coordinates onto which the projection is an isomorphism, all these determinants change by the same nonzero factor.
We renumber the classes such that the selected classes are $1, \ldots, r$.
We call the classes $1, \ldots, r$ the \emph{basis classes} and the classes in $\calN \coloneqq \{r+1, \ldots, n\}$ the \emph{nonbasis classes}.
The configurations $\vc_1, \ldots, \vc_r$ of the basis classes are called the \emph{basis configurations}.
The number of nonbasis classes is $L \coloneqq n - r$.
Throughout, we use the index $j$ for basis classes and the index $\ell$ for arbitrary classes.

\begin{lemma}[Basis]
  \label{lem:basis}
  The class vectors $\vv_1, \ldots, \vv_r$ form a basis of $W$.
  For every nonbasis class $\ell \in \calN$, let $\vlambda_\ell \in \R^r$ be the coordinate vector of $\vv_\ell$ with respect to this basis, i.e.,
  \begin{equation}
    \label{eq:coordinates}
    \vv_\ell = \sum_{j=1}^{r} \lambda_{\ell j} \, \vv_j .
  \end{equation}
  Then every $r \times r$ submatrix of the matrix $M \coloneqq (\ve_1, \ldots, \ve_r, \vlambda_{r+1}, \ldots, \vlambda_n) \in \R^{r \times n}$ has a determinant of absolute value at most $1$.
\end{lemma}

\begin{proof}
  We apply \autoref{lem:maxdet} to the vectors $\vu_\ell \coloneqq \pi_R(\vv_\ell)$ for $\ell \in [n]$, which span $\R^r$.
  By our choice of the basis classes, $\abs{\det(\vu_1, \ldots, \vu_r)}$ is maximum.
  Hence, $\vu_1, \ldots, \vu_r$ form a basis of $\R^r$, and every $r \times r$ submatrix of the matrix of the coordinate vectors of $\vu_1, \ldots, \vu_n$ has a determinant of absolute value at most $1$.
  The coordinate vector of $\vu_j$ is $\ve_j$ for $j \in [r]$.
  Since $\pi_R$ is an isomorphism between $W$ and $\R^r$, the vectors $\vv_1, \ldots, \vv_r$ form a basis of $W$, and the equation $\vu_\ell = \sum_{j=1}^{r} \lambda_{\ell j} \vu_j$ is equivalent to \eqref{eq:coordinates}.
  Thus, the matrix of the coordinate vectors is $M$.
\end{proof}

For a set $S \subseteq \calN$ of nonbasis classes, we define
\[
  \vC(S) \coloneqq \sum_{\ell \in S} \vlambda_\ell \in \R^r
\]
and denote the components of this vector by $C_1(S), \ldots, C_r(S)$.
Summing \eqref{eq:coordinates} over all $\ell \in S$ yields
\begin{equation}
  \label{eq:fractrade}
  \sum_{\ell \in S} x_\ell \, \ctilde_\ell = \sum_{j=1}^{r} x_j C_j(S) \, \ctilde_j .
\end{equation}
If the numbers $x_j C_j(S)$ were non-negative integers, we could trade all bins of the classes in $S$ for $x_j C_j(S)$ additional bins of each basis class $j$ without changing the packed items or the number of bins.
In general, they are not integers.
We therefore split $x_j C_j(S)$ into its integer part $\floor{x_j C_j(S)}$ and its fractional part
\[
  f_j(S) \coloneqq x_j C_j(S) - \floor{x_j C_j(S)} \in [0,1) \qquad\text{for } j \in [r],
\]
and we collect the fractional parts in the vector $\vf(S) \coloneqq (f_1(S), \ldots, f_r(S)) \in [0,1)^r$.
With this notation, \eqref{eq:fractrade} reads
\begin{equation}
  \label{eq:trade}
  \sum_{\ell \in S} x_\ell \, \ctilde_\ell
  = \sum_{j=1}^{r} \floor{x_j C_j(S)} \, \ctilde_j \; + \; \sum_{j=1}^{r} f_j(S) \, \ctilde_j .
\end{equation}
We call the last sum the \emph{remainder} of $S$.

\subsubsection{The Exchange Defined by Two Sets of Classes}

Given two sets $S, U \subseteq \calN$ of nonbasis classes that are sufficiently similar, our goal is to eliminate all bins of the classes in $S \setminus U$ and, in return, double the classes in $U \setminus S$.
Doubling the classes in $U \setminus S$ rather than introducing new configurations ensures that the support does not grow.
By \eqref{eq:trade}, applied to $S$ and to $U$, this modification changes the packed items and the number of bins in the same way as removing $\floor{x_j C_j(S)} - \floor{x_j C_j(U)}$ bins of each basis class $j$, up to the difference of the two remainders.
We therefore compensate by adding that many bins of each basis class $j$, which yields the new multiplicities $x' = (x'_1, \ldots, x'_n)$ defined by
\[
  x'_\ell \coloneqq
  \begin{cases}
    0                                                            & \text{for } \ell \in S \setminus U,                  \\
    2 x_\ell                                                     & \text{for } \ell \in U \setminus S,                  \\
    x_\ell                                                       & \text{for } \ell \in \calN \setminus (S \symdiff U), \\
    x_\ell + \floor{x_\ell C_\ell(S)} - \floor{x_\ell C_\ell(U)} & \text{for } \ell \in [r] .
  \end{cases}
\]
To track the difference between the two remainders, we also define the vectors
\[
  \vdelta \coloneqq \vf(S) - \vf(U) \in (-1,1)^r
  \qquad\text{and}\qquad
  \vE \coloneqq \sum_{j=1}^{r} \delta_j \, \vc_j .
\]
The following lemma gives two conditions \Cref{cond:cell,cond:sum}, required for our desired class exchange.

\begin{lemma}[Class Exchange]
  \label{lem:trade}
  Let $S, U \subseteq \calN$ be two sets of nonbasis classes satisfying
  \begin{align}
    \norm{\vC(S) - \vC(U)}_\infty & < 1 \qquad\text{and} \tag{C1}\label{cond:cell}     \\
    \sum_{j=1}^{r} f_j(S)         & = \sum_{j=1}^{r} f_j(U) . \tag{C2}\label{cond:sum}
  \end{align}
  Then $\vE \in \Z^d$, and $x'$ is a packing of $\va - \vE$ into $m$ bins using only configurations of the classes in $[n] \setminus (S \setminus U)$; that is, $x'_\ell \in \Z_{\geq 0}$ for all $\ell \in [n]$ and
  \begin{equation}
    \label{eq:newpacking}
    \sum_{\ell=1}^{n} x'_\ell \, \ctilde_\ell = (\va - \vE, \, m) .
  \end{equation}
  Moreover, $x'_j \geq 1$ for every basis class $j \in [r]$ with $\delta_j < 0$.
\end{lemma}

\begin{proof}
  By \eqref{eq:trade}, each remainder is the difference of two integer vectors, so the remainders of $S$ and $U$ are integer vectors.
  Their difference is
  \[
    \sum_{j=1}^{r} f_j(S) \, \ctilde_j - \sum_{j=1}^{r} f_j(U) \, \ctilde_j
    = \sum_{j=1}^{r} \delta_j \, \ctilde_j
    = \Bigl( \vE, \; \sum_{j=1}^{r} \delta_j \Bigr)
    = (\vE, 0) ,
  \]
  where the last equality uses \eqref{cond:sum}.
  In particular, $\vE \in \Z^d$.

  Next, we compare $x'$ to the original packing $x$.
  Since the classes in $S \cap U$ cancel, applying \eqref{eq:trade} to $S$ and to $U$ gives
  \begin{align*}
    \sum_{\ell=1}^{n} (x'_\ell - x_\ell) \, \ctilde_\ell
     & = - \sum_{\ell \in S \setminus U} x_\ell \, \ctilde_\ell + \sum_{\ell \in U \setminus S} x_\ell \, \ctilde_\ell + \sum_{j=1}^{r} \bigl( \floor{x_j C_j(S)} - \floor{x_j C_j(U)} \bigr) \ctilde_j                      \\
     & = - \Bigl( \sum_{\ell \in S} x_\ell \, \ctilde_\ell - \sum_{j=1}^{r} \floor{x_j C_j(S)} \, \ctilde_j \Bigr) + \Bigl( \sum_{\ell \in U} x_\ell \, \ctilde_\ell - \sum_{j=1}^{r} \floor{x_j C_j(U)} \, \ctilde_j \Bigr) \\
     & = - \sum_{j=1}^{r} f_j(S) \, \ctilde_j + \sum_{j=1}^{r} f_j(U) \, \ctilde_j
    = -(\vE, 0) .
  \end{align*}
  Because $\sum_{\ell=1}^{n} x_\ell \, \ctilde_\ell = (\va, m)$, this proves \eqref{eq:newpacking}.

  It remains to verify the bounds on the multiplicities.
  For every nonbasis class $\ell \in \calN$, we have $x'_\ell \in \{0, x_\ell, 2 x_\ell\} \subseteq \Z_{\geq 0}$ by definition, with $x'_\ell = 0$ for $\ell \in S \setminus U$.
  For a basis class $j \in [r]$, the definition of the fractional parts gives
  \[
    x'_j = x_j + x_j \bigl( C_j(S) - C_j(U) \bigr) - \delta_j = x_j \bigl( 1 + C_j(S) - C_j(U) \bigr) - \delta_j .
  \]
  By \eqref{cond:cell}, $1 + C_j(S) - C_j(U) > 0$; since $x_j \geq 1$, it follows that $x'_j > -\delta_j$.
  Because $x'_j$ is an integer and $\delta_j < 1$, this implies $x'_j \geq 0$, and if $\delta_j < 0$, it implies $x'_j \geq 1$.
\end{proof}

Compared to $\va$, the packing $x'$ lacks $E_i$ items of every type $i$ with $E_i > 0$ and contains $\abs{E_i}$ excess items of every type $i$ with $E_i < 0$.
To restore the demand vector $\va$, let $J \coloneqq \{ j \in [r] \mid \delta_j < 0 \}$ be the set of \emph{template classes}.
By \autoref{lem:trade}, $x'$ contains at least one bin of class $j$ for every $j \in J$; we select one such bin per class and call these $\abs{J}$ bins the \emph{template bins}.
Together, the template bins hold the items counted by $\vq \coloneqq \sum_{j \in J} \vc_j$, so turning $x'$ into a packing of $\va$ reduces to replacing their contents by the items counted by
\begin{equation}
  \label{eq:target}
  \vq + \vE = \sum_{j \in J} (1 + \delta_j) \, \vc_j + \sum_{j \in [r] \setminus J} \delta_j \, \vc_j .
\end{equation}
This vector is integral by \autoref{lem:trade}, and it is non-negative because $1 + \delta_j > 0$ for $j \in J$ and $\delta_j \geq 0$ for $j \notin J$.
Moreover, by \eqref{cond:sum}, the coefficients of the basis configurations on the right-hand side of \eqref{eq:target} sum to $\abs{J}$, so the total size of the replacement items does not exceed $\abs{J}$, the total capacity of the template bins.
Volume alone does not guarantee that these items fit into $\abs{J}$ bins without splitting items; in the next section, we establish a sufficient condition (requiring $\vf(S)$ and $\vf(U)$ to be close in a suitable sense) under which the template bins can be repacked as desired after setting aside a small total item size.
\section{Slots, Bundles, and the Repacking Lemma}
\label{sec:slots}

In this section, we develop the tools to repack the template bins.
For this, we introduce a hierarchy that is based on the binary representation of the item sizes and of the item counts of a bin.
Hierarchies of this kind are natural in \binpacking; for instance, the classical algorithm First Fit Decreasing is optimal for instances with divisible item sizes~\cite{CoffmanGJ87}.

We start with the important definitions.
\subsection{Definitions and Basics}

\begin{figure}[t]
  \centering
  \begin{tikzpicture}[x=8.6cm,y=0.62cm,font=\footnotesize]
    \foreach \h/\n/\y in {0/1/0,1/2/-1.75,2/4/-3.5,3/8/-5.25} {
        \pgfmathsetmacro{\w}{1/\n}
        \foreach \k in {1,...,\n} {
            \draw[cgray] ({(\k-1)*\w},\y) rectangle ({\k*\w},\y+0.8);
          }
        \node[anchor=east] at (-0.015,\y+0.4) {depth $\h$};
      }
    \node[anchor=west] at (1.015,0.4) {sizes in $(\frac12, 1]$};
    \node[anchor=west] at (1.015,-1.35) {sizes in $(\frac14, \frac12]$};
    \node[anchor=west] at (1.015,-3.1) {sizes in $(\frac18, \frac14]$};
    \node[anchor=west] at (1.015,-4.85) {sizes in $(\frac1{16}, \frac18]$};
    \draw[fill=cdepthB] (0,-1.75) rectangle (0.45,-0.95);
    \node[anchor=north west,inner sep=1.5pt] at (0,-1.82) {type $1$: \ $s_1 = 0.45 = 2^{-1} \cdot 0.9$};
    \draw[fill=cdepthC] (0,-3.5) rectangle (0.2,-2.7);
    \node[anchor=north west,inner sep=1.5pt] at (0,-3.57) {type $2$: \ $s_2 = 0.2 = 2^{-2} \cdot 0.8$};
    \draw[fill=cdepthD] (0,-5.25) rectangle (0.07,-4.45);
    \node[anchor=north west,inner sep=1.5pt] at (0,-5.32) {type $3$: \ $s_3 = 0.07 = 2^{-3} \cdot 0.56$};
  \end{tikzpicture}
  \caption{Depth and mantissa.
    The row of depth $h$ shows the unit interval subdivided into boxes of length $2^{-h}$.
    An item of depth $g$ fits into a box of length $2^{-g}$ and fills more than half of it; the filled fraction is its mantissa.
    The three colored items are the item types of our running example: $s_1 = 0.45$ with $(g_1, \mu_1) = (1, 0.9)$, $s_2 = 0.2$ with $(g_2, \mu_2) = (2, 0.8)$, and $s_3 = 0.07$ with $(g_3, \mu_3) = (3, 0.56)$.}
  \label{fig:depth}
\end{figure}
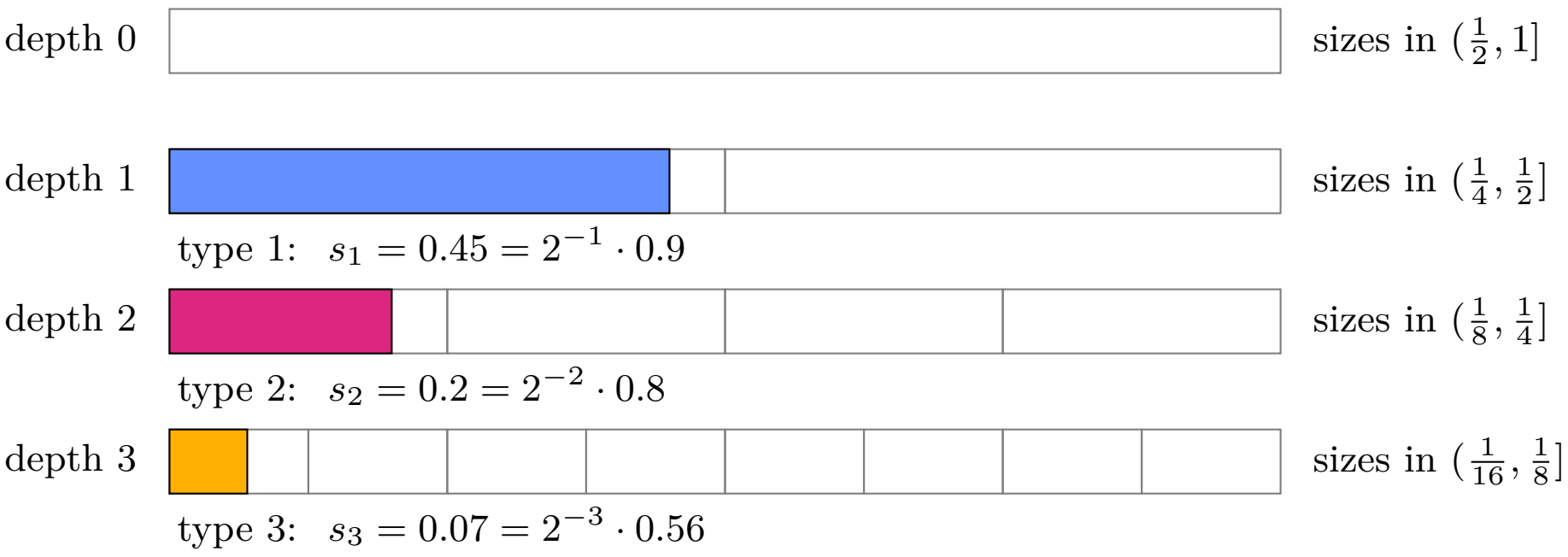

We write every item size as a power of two times a number between $1/2$ and $1$; see \autoref{fig:depth} for an illustration.

\begin{definition}[Depth and mantissa]
  \label{def:depth}
  For every item type $i \in [d]$, the \emph{depth} of $i$ is $g_i \coloneqq \floor{\log (1/s_i)} \in \Z_{\geq 0}$ and the \emph{mantissa} of $i$ is $\mu_i \coloneqq 2^{g_i} s_i$.
  Thus,
  \[
    s_i = 2^{-g_i} \mu_i \qquad\text{with}\qquad \tfrac{1}{2} < \mu_i \leq 1 .
  \]
  We denote the maximum depth by $H \coloneqq \max_{i \in [d]} g_i$.
\end{definition}

The depth describes the order of magnitude of an item: the items of depth $g$ are exactly those with a size in $(2^{-g-1}, 2^{-g}]$.
The mantissa describes the size of an item relative to $2^{-g}$.
Two items of the same depth are compared by their mantissas, while items of different depths can have the same mantissa.

From now on, w.l.o.g., we assume that the item types are numbered such that their mantissas are non-increasing, i.e., $\mu_1 \geq \mu_2 \geq \dots \geq \mu_d$.
A renumbering only permutes the first $d$ components of all vectors of \autoref{sec:basis}; the basis classes and the vectors $\vlambda_\ell$, $\vC(S)$, and $\vf(S)$ are not affected.
We call the index $i$ also the \emph{rank} of type $i$; a smaller rank means a larger (or equal) mantissa.
For every $h \in \{0, \ldots, H\}$, let $I_{\geq h} \coloneqq \{ i \in [d] \mid g_i \geq h \}$ be the set of item types of depth at least $h$, and set $d_h \coloneqq \abs{I_{\geq h}}$.
Note that $[d] = I_{\geq 0} \supseteq I_{\geq 1} \supseteq \dots \supseteq I_{\geq H} \neq \emptyset$.

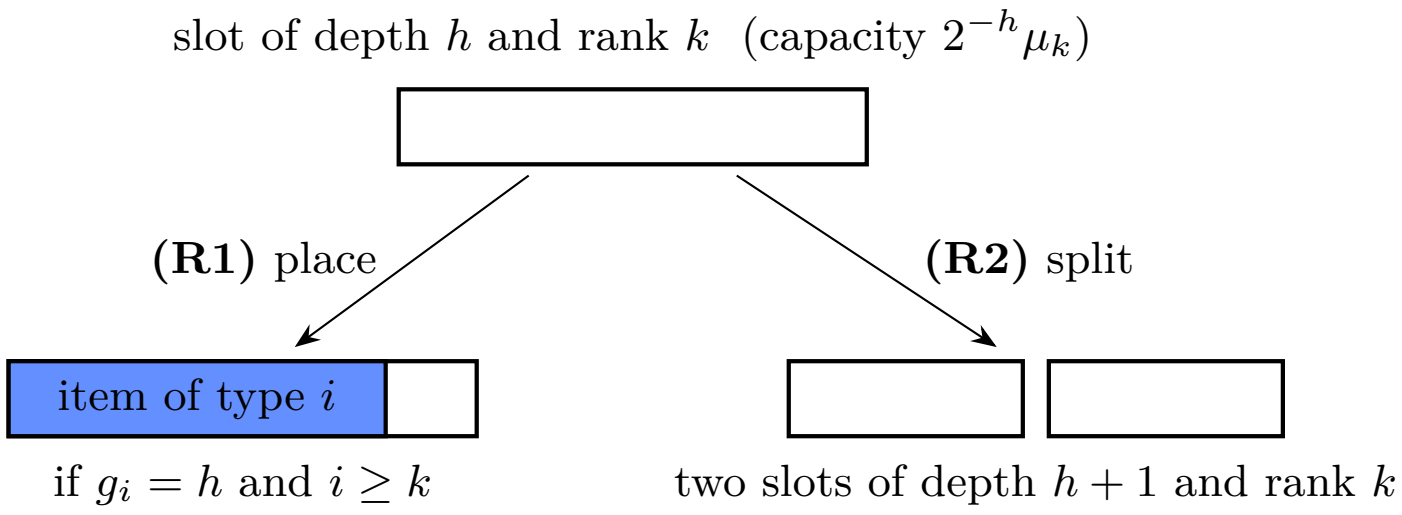
\begin{figure}[t]
  \centering
  \begin{tikzpicture}[x=8.6cm,y=0.62cm,font=\footnotesize,>=Stealth]
    \draw[thick] (0.32,0) rectangle (0.68,0.8);
    \node[anchor=south] at (0.5,0.9) {slot of depth $h$ and rank $k$ \ (capacity $2^{-h}\mu_k$)};
    \draw[thick] (0.02,-2.9) rectangle (0.38,-2.1);
    \draw[thick,fill=cdepthB] (0.02,-2.9) rectangle (0.31,-2.1);
    \node at (0.165,-2.5) {item of type $i$};
    \draw[->] (0.42,-0.12) -- (0.24,-1.95) node[midway,left=3pt] {\textbf{(R1)} place};
    \node[anchor=north] at (0.2,-3.0) {if $g_i = h$ and $i \geq k$};
    \draw[thick] (0.62,-2.9) rectangle (0.80,-2.1);
    \draw[thick] (0.82,-2.9) rectangle (1.00,-2.1);
    \draw[->] (0.58,-0.12) -- (0.78,-1.95) node[midway,right=7pt] {\textbf{(R2)} split};
    \node[anchor=north] at (0.81,-3.0) {two slots of depth $h+1$ and rank $k$};
  \end{tikzpicture}
  \caption{The two rules for slots.
    A slot of depth $h$ and rank $k$ either holds one item of depth $h$ and rank at least $k$ (its mantissa is then at most $\mu_k$), or it is split into two slots of the next depth with the same rank.}
  \label{fig:slots}
\end{figure}

A slot is a container for items that is located at a certain depth of the hierarchy.
Its capacity and the item types that it can hold are determined by its depth and its rank.

\begin{definition}[Slots]
  \label{def:slot}
  A \emph{slot} of depth $h \in \{0, \ldots, H\}$ and rank $k \in \{0, 1, \ldots, d\}$ is a container of capacity $2^{-h} \mu_k$, where $\mu_0 \coloneqq 1$.
  Slots are used according to the following two rules.
  \begin{description}
    \item[(R1) Placing.] A slot of depth $h$ and rank $k$ can hold one item of type $i$ if $g_i = h$ and $i \geq k$.
    \item[(R2) Splitting.] A slot of depth $h < H$ and rank $k$ can be split into two slots of depth $h+1$ and rank $k$.
  \end{description}
  Every slot is used at most once: it either receives one item by (R1), or it is replaced by two slots by (R2), or it stays empty.
\end{definition}

The rules are illustrated in \autoref{fig:slots}.
Rule~(R1) respects the capacity of the slot: since $i \geq k$ implies $\mu_i \leq \mu_k$, the item has size $2^{-h} \mu_i \leq 2^{-h} \mu_k$.
Rule~(R2) preserves the total capacity.
Note that (R1) is more restrictive than necessary when two types have the same mantissa; this is harmless and keeps the rules simple.
We record the following consequence.

\begin{observation}
  \label{obs:capacity}
  If items are placed into a slot or into slots that are obtained from it by repeated splitting, then the total size of these items is at most the capacity of the slot.
\end{observation}

Indeed, Rule~(R2) preserves the total capacity of the slots that are obtained from the original slot, each of these slots holds at most one item, and the size of this item is at most the capacity of the slot that holds it.
We will use slots to subdivide the capacity of a bin: if the capacities of a collection of slots sum to at most $1$, then all items that are placed into these slots (after any number of splits) fit together into one bin by \autoref{obs:capacity}.

A slot of depth $h$ and rank $k$ can be split $g - h$ times into $2^{g-h}$ slots of depth $g \geq h$.
Hence, it can hold $2^{g-h}$ items of a type $i$ of depth $g$ with $i \geq k$.
This suggests grouping the items of a bin into packets whose cardinalities are powers of two.
The binary representation of the item counts yields a canonical grouping.

Let $\vc$ be a configuration and let $i \in [d]$.
Since $\vs\tp\vc \leq 1$ and $s_i > 2^{-g_i - 1}$, we have $c_i \leq 1/s_i < 2^{g_i + 1}$.
Hence, $c_i$ has a binary representation with $g_i + 1$ digits:
there are unique numbers $\bit{0}{i}(\vc), \bit{1}{i}(\vc), \ldots, \bit{g_i}{i}(\vc) \in \{0,1\}$ such that
\begin{equation}
  \label{eq:bits}
  c_i = \sum_{h=0}^{g_i} 2^{g_i - h} \, \bit{h}{i}(\vc) .
\end{equation}
Note that $\bit{0}{i}(\vc)$ is the most significant digit and $\bit{g_i}{i}(\vc)$ is the least significant one.

\begin{definition}[Bundles]
  \label{def:bundle}
  Consider a bin with configuration $\vc$.
  For every type $i \in [d]$ and every $h \in \{0, \ldots, g_i\}$ with $\bit{h}{i}(\vc) = 1$, we group $2^{g_i - h}$ items of type $i$ of this bin into a \emph{bundle of depth $h$ and type $i$}.
  By \eqref{eq:bits}, every item of the bin belongs to exactly one bundle.
  The \emph{rank} of a bundle is the rank $i$ of its type.
\end{definition}

A bundle of depth $h$ and type $i$ has size $2^{g_i - h} s_i = 2^{-h} \mu_i$.
Thus, it behaves like a single item of depth $h$ with mantissa $\mu_i$, and its size is exactly the capacity of a slot of depth $h$ and rank $i$.
A bundle of depth $g_i$ and type $i$ is a single item.
Only the types in $I_{\geq h}$ can have bundles of depth $h$.
\autoref{fig:bundles} shows the bundles of three configurations.

\begin{figure}[t]
  \centering
  \begin{tikzpicture}[x=8.6cm,y=0.62cm,font=\footnotesize]
    \node[anchor=east] at (-0.015,0.4) {$\vc_1 = (1,1,5)$};
    \draw[fill=cdepthB] (0,0) rectangle (0.45,0.8); \node at (0.225,0.4) {type $1$};
    \draw[fill=cdepthB] (0.45,0) rectangle (0.73,0.8);
    \foreach \x in {0.52,0.59,0.66} { \draw[densely dotted] (\x,0) -- (\x,0.8); }
    \node[anchor=south,inner sep=1.5pt] at (0.59,0.82) {$4 \times$ type $3$};
    \draw[fill=cdepthC] (0.73,0) rectangle (0.93,0.8); \node at (0.83,0.4) {type $2$};
    \draw[fill=cdepthD] (0.93,0) rectangle (1.0,0.8); \node at (0.965,0.4) {$3$};
    \node[anchor=east] at (-0.015,-1.3) {$\vc_2 = (2,0,1)$};
    \draw[fill=cdepthA] (0,-1.7) rectangle (0.9,-0.9);
    \draw[densely dotted] (0.45,-1.7) -- (0.45,-0.9);
    \node[anchor=south,inner sep=1.5pt] at (0.45,-0.88) {$2 \times$ type $1$};
    \draw[fill=cdepthD] (0.9,-1.7) rectangle (0.97,-0.9); \node at (0.935,-1.3) {$3$};
    \draw (0.97,-1.7) rectangle (1.0,-0.9);
    \node[anchor=east] at (-0.015,-3.0) {$\vc_3 = (0,3,5)$};
    \draw[fill=cdepthB] (0,-3.4) rectangle (0.4,-2.6);
    \draw[densely dotted] (0.2,-3.4) -- (0.2,-2.6);
    \node[anchor=south,inner sep=1.5pt] at (0.2,-2.58) {$2 \times$ type $2$};
    \draw[fill=cdepthB] (0.4,-3.4) rectangle (0.68,-2.6);
    \foreach \x in {0.47,0.54,0.61} { \draw[densely dotted] (\x,-3.4) -- (\x,-2.6); }
    \node[anchor=south,inner sep=1.5pt] at (0.54,-2.58) {$4 \times$ type $3$};
    \draw[fill=cdepthC] (0.68,-3.4) rectangle (0.88,-2.6); \node at (0.78,-3.0) {type $2$};
    \draw[fill=cdepthD] (0.88,-3.4) rectangle (0.95,-2.6); \node at (0.915,-3.0) {$3$};
    \draw (0.95,-3.4) rectangle (1.0,-2.6);
    \node[anchor=west] at (0.0,-4.75) {bundles of};
    \foreach \x/\c/\t in {0.19/cdepthA/0,0.39/cdepthB/1,0.59/cdepthC/2,0.79/cdepthD/3} {
        \draw[fill=\c] (\x,-5.0) rectangle ++(0.035,0.5);
        \node[anchor=west] at (\x+0.04,-4.75) {depth $\t$};
      }
  \end{tikzpicture}

  \medskip
  {\footnotesize
    \newcommand{\depthbox}[1]{\tikz[baseline=0.1ex]{\draw[fill=#1] (0,0) rectangle (0.22,0.22);}}
    \begin{tabular}{@{}l@{\hspace{2em}}ccc@{\hspace{2em}}ccc@{\hspace{2em}}ccc@{\hspace{2em}}ccc@{}}
                      & \multicolumn{3}{c}{\depthbox{cdepthA}\; $B_0$} & \multicolumn{3}{c}{\depthbox{cdepthB}\; $B_1$} & \multicolumn{3}{c}{\depthbox{cdepthC}\; $B_2$} & \multicolumn{3}{c}{\depthbox{cdepthD}\; $B_3$}                                                                                 \\
      \cmidrule(lr){2-4} \cmidrule(lr){5-7} \cmidrule(lr){8-10} \cmidrule(lr){11-13}
                      & $\vc_1$                                        & $\vc_2$                                        & $\vc_3$                                        & $\vc_1$                                        & $\vc_2$ & $\vc_3$ & $\vc_1$ & $\vc_2$ & $\vc_3$ & $\vc_1$ & $\vc_2$ & $\vc_3$ \\[1pt]
      row of type $1$ & $0$                                            & $1$                                            & $0$                                            & $1$                                            & $0$     & $0$     &         &         &         &         &         &         \\
      row of type $2$ & $0$                                            & $0$                                            & $0$                                            & $0$                                            & $0$     & $1$     & $1$     & $0$     & $1$     &         &         &         \\
      row of type $3$ & $0$                                            & $0$                                            & $0$                                            & $1$                                            & $0$     & $1$     & $0$     & $0$     & $0$     & $1$     & $1$     & $1$     \\
    \end{tabular}}
  \caption{Bundles of three bins for the item types of \autoref{fig:depth} with $(g_1, g_2, g_3) = (1, 2, 3)$.
    For example, the bin with configuration $\vc_1$ contains five items of type $3$; since $5 = 2^{3-1} + 2^{3-3}$, they form one bundle of depth $1$ (four items) and one bundle of depth $3$ (one item).
    Dotted lines separate the items of a bundle that consists of several items, and a label $3$ stands for a single item of type $3$.
    Below, the bundle matrices $B_0, \ldots, B_3$ of $\vc_1, \vc_2, \vc_3$ (\autoref{def:bundlematrix}) are shown: the column $\vc_j$ of $B_h$ indicates which bundles of depth $h$ a bin with configuration $\vc_j$ contains, and $B_h$ has a row only for the types in $I_{\geq h}$, where $I_{\geq 0} = I_{\geq 1} = \{1,2,3\}$, $I_{\geq 2} = \{2,3\}$, and $I_{\geq 3} = \{3\}$.}
  \label{fig:bundles}
\end{figure}

For every configuration $\vc$, multiplying \eqref{eq:bits} by $s_i = 2^{-g_i}\mu_i$ and summing over the types gives
\begin{equation}
  \label{eq:bundlesize}
  \sum_{h=0}^{H} \sum_{i \in I_{\geq h}} \bit{h}{i}(\vc) \, 2^{-h} \mu_i = \vs\tp\vc \leq 1 ,
\end{equation}
because $h \leq g_i$ is equivalent to $i \in I_{\geq h}$.
Thus the sizes of the bundles of a bin sum up to the size of its content.
Hence, we can subdivide a bin with configuration $\vc$ into slots: one slot of depth $h$ and rank $i$ for every bundle of depth $h$ and type $i$.
Weighting each bundle of depth $h$ by $2^{-h}$ and using $\mu_i > 1/2$ in \eqref{eq:bundlesize} gives
\begin{equation}
  \label{eq:bundlemass}
  \sum_{h=0}^{H} 2^{-h} \sum_{i \in I_{\geq h}} \bit{h}{i}(\vc) \leq 2 .
\end{equation}

We now turn to the basis configurations $\vc_1, \ldots, \vc_r$ of \autoref{sec:basis}.
\begin{definition}[Bundle matrices]
  \label{def:bundlematrix}
  For every depth $h \in \{0, \ldots, H\}$, the \emph{bundle matrix} $B_h \in \{0,1\}^{I_{\geq h} \times [r]}$ is the matrix with the entries
  \[
    (B_h)_{ij} \coloneqq \bit{h}{i}(\vc_j) \qquad\text{for } i \in I_{\geq h} \text{ and } j \in [r] .
  \]
\end{definition}

That is, the rows of $B_h$ correspond to the item types of depth at least $h$, the columns correspond to the basis classes, and the entry $(B_h)_{ij}$ indicates whether a bin of basis class $j$ contains a bundle of depth $h$ and type $i$ (see \autoref{fig:bundles}).
For a vector $\vkappa \in \R^r$, the vector $B_h \vkappa \in \R^{I_{\geq h}}$ has the components $(B_h \vkappa)_i = \sum_{j=1}^{r} \kappa_j \, \bit{h}{i}(\vc_j)$.
We interpret $(B_h \vkappa)_i$ as the number of bundles of depth $h$ and type $i$ in the combination $\sum_{j=1}^{r} \kappa_j \vc_j$ of the basis configurations; this number can be fractional or negative.
By \eqref{eq:bits}, the bundles of all depths add up to the items of the combination:
\begin{equation}
  \label{eq:bundlesum}
  \sum_{h=0}^{g_i} 2^{g_i - h} \, (B_h \vkappa)_i = \sum_{j=1}^{r} \kappa_j \, (\vc_j)_i \qquad\text{for all } i \in [d] .
\end{equation}
We will compare bundles and slots along the ranks.
For a vector $\vz \in \R^{I_{\geq h}}$ and $k \in [d]$, we call
\[
  \sum_{i \in I_{\geq h},\, i \leq k} z_i
\]
the \emph{$k$-th prefix sum} of $\vz$.
If $\vz$ counts bundles of depth $h$, then the $k$-th prefix sum counts the bundles of depth $h$ whose type has rank at most $k$.

\subsection{The Repacking Lemma}

Suppose that we are given a collection of slots and that we want to place items into them according to the rules (R1) and (R2).
The following lemma states that it suffices to check a condition for bundles, separately for each depth.
The condition compares the number of bundles with the number of slots for every prefix of the ranks, it tolerates an error of $w_h$ at depth $h$, and, most importantly, it allows the numbers of bundles to be \emph{fractional}.

Suppose we are given, for every depth $h \in \{0, \ldots, H\}$, a tolerance $w_h \in \R_{\geq 0}$ as well as $\sigma^{(h)}_i \in \Z_{\geq 0}$ slots of depth $h$ and rank $i$ and a target number of bundles $y^{(h)}_i \in \R_{\geq 0}$ for each $i \in I_{\geq h}$.
These bundle numbers correspond to
\[
  N_i \coloneqq \sum_{h=0}^{g_i} 2^{g_i - h} \, y^{(h)}_i
\]
items of each type $i \in [d]$.

\begin{lemma}[Repacking Lemma]
  \label{lem:repacking}
  With $\sigma^{(h)}_i$, $y^{(h)}_i$, $w_h$, and $N_i$ as above, suppose that
  \begin{alphaenumerate}
    \item $N_i$ is an integer for every type $i \in [d]$, and \label{item:integral}
    \item for every depth $h \in \{0, \ldots, H\}$ and every $k \in [d]$, \label{item:prefix}
    \[
      \sum_{i \in I_{\geq h},\, i \leq k} y^{(h)}_i \leq \sum_{i \in I_{\geq h},\, i \leq k} \sigma^{(h)}_i + w_h .
    \]
  \end{alphaenumerate}
  Then $N_i$ items of each type $i \in [d]$ can be placed simultaneously into the given slots according to rules~(R1) and~(R2), except for a set of items of total size at most $\sum_{h=0}^{H} 2^{-h} w_h$.
\end{lemma}

Condition~(\ref{item:prefix}) states that at every depth $h$ the bundles of rank at most $k$ outnumber the slots of rank at most $k$ by at most $w_h$.
If all numbers $y^{(h)}_i$ were integers and all tolerances were zero, the lemma would follow directly from \autoref{lem:staircase}: every bundle of depth $h$ could be assigned a slot of depth $h$ of at most its rank, which could then be split until it holds the items of the bundle.
The point of the lemma is that fractional bundle counts and fractional tolerances work just as well.

\begin{proof}
  We process the depths $h = 0, 1, \ldots, H$ in order.
  In round $h$, we place all items of depth $h$, keep enough slots free for items of larger depth, and split the remaining free slots for the next round.
  The tolerance $w_h$ allows a shortfall of slots at depth $h$. We cover these shortfalls with additional \emph{reserve slots} of rank $0$. At the end, we set aside the items assigned to reserve slots or to slots obtained by splitting them.
  Specifically, set $\rho_{-1} \coloneqq 0$ and $\rho_h \coloneqq 2 \rho_{h-1} + w_h$ for $h = 0, \ldots, H$, so that $\rho_h = \sum_{h'=0}^{h} 2^{h-h'} w_{h'}$ measures the cumulative tolerance up to depth $h$ in slots of depth $h$.
  At each depth $h \in \{0, \ldots, H\}$, we provide
  \[
    \beta_h \coloneqq \floor{\rho_h} - 2 \floor{\rho_{h-1}}
  \]
  reserve slots of depth $h$ and rank $0$.
  Each $\beta_h$ is a non-negative integer because $\rho_h \geq 2 \rho_{h-1}$. Thus, $\floor{\rho_h} \geq \floor{2 \rho_{h-1}} \geq 2 \floor{\rho_{h-1}}$.
  Since a slot of depth $h$ and rank $0$ has capacity $2^{-h}$, the total capacity of all reserve slots is:
  \begin{equation}
    \label{eq:reserve}
    \sum_{h=0}^{H} 2^{-h} \beta_h
    = \sum_{h=0}^{H} \Bigl( 2^{-h} \floor{\rho_h} - 2^{-(h-1)} \floor{\rho_{h-1}} \Bigr)
    = 2^{-H} \floor{\rho_H}
    \leq 2^{-H} \rho_H
    = \sum_{h=0}^{H} 2^{-h} w_h .
  \end{equation}
  By \autoref{obs:capacity} and \eqref{eq:reserve}, setting aside all items placed into reserve slots or their descendants removes at most $\sum_{h=0}^{H} 2^{-h} w_h$ total item size.
  It therefore suffices to place \emph{all} items into the given slots together with the reserve slots.

  To track the bundles carried into round $h$, we define for every $h \in \{0, \ldots, H\}$ and $i \in I_{\geq h}$ the accumulated bundle count
  \[
    Y^{(h)}_i \coloneqq \sum_{h'=0}^{h} 2^{h-h'} \, y^{(h')}_i ,
  \]
  which counts all bundles of type $i$ from depths up to $h$ in units of depth-$h$ bundles.
  With $Y^{(-1)}_i \coloneqq 0$, these numbers satisfy the recurrence $Y^{(h)}_i = 2 Y^{(h-1)}_i + y^{(h)}_i$, and by (\ref{item:integral}) we have $Y^{(g_i)}_i = N_i$ for every type $i \in [d]$.
  At the beginning of round $h$, we maintain a collection $\mathcal{F}_h$ of \emph{free slots} of depth $h$, starting with $\mathcal{F}_0$ consisting of the given slots and the $\beta_0$ reserve slots of depth $0$; for $h \geq 1$, $\mathcal{F}_h$ is constructed at the end of round $h-1$.
  Writing $F_h(k)$ for the number of slots in $\mathcal{F}_h$ of rank at most $k$, we prove by induction on $h$ that the invariant
  \begin{equation}
    \label{eq:invariant}
    F_h(k) \; \geq \; \floor{\rho_h} + \Ceil{\, \sum_{i \in I_{\geq h},\, i \leq k} Y^{(h)}_i - \rho_h } \qquad\text{for all } k \in \{0, 1, \ldots, d\}
  \end{equation}
  holds at the beginning of every round $h$.
  Intuitively, ignoring rounding, \eqref{eq:invariant} says that the free slots of rank at most $k$ suffice for all remaining bundles of rank at most $k$; to account for integrality, we separate out the $\floor{\rho_h}$ reserve slots that would remain free if none had been used yet, and require the remaining free slots to cover the excess bundle demand beyond $\rho_h$, rounded up.
  Note that for $k = 0$ all sums over $i \leq k$ are empty, and Condition~(\ref{item:prefix}) still holds at $k = 0$ since $w_h \geq 0$.
  In particular, the base case $h = 0$ follows directly from Condition~(\ref{item:prefix}): since $F_0(k) = \beta_0 + \sum_{i \in I_{\geq 0},\, i \leq k} \sigma^{(0)}_i$ with $\beta_0 = \floor{\rho_0}$, $Y^{(0)}_i = y^{(0)}_i$, and $\rho_0 = w_0$, we have $\sum_{i \in I_{\geq 0},\, i \leq k} Y^{(0)}_i - \rho_0 \leq \sum_{i \in I_{\geq 0},\, i \leq k} \sigma^{(0)}_i$, and because the right-hand side is an integer, the inequality still holds after rounding the left-hand side up.

  \begin{figure}[t]
    \centering
    \begin{tikzpicture}[x=1cm,y=0.62cm,font=\footnotesize,>=Stealth]
      \node[anchor=west] at (-0.05,2.3) {\textbf{Round $h$:} free slots of depth $h$, sorted by rank};
      \foreach \x/\w/\r in {0/2.0/0,2.2/1.85/1,4.25/1.7/2,6.15/1.7/2,8.05/1.55/3,9.8/1.3/5} {
          \node[anchor=south] at (\x+0.5*\w,0.95) {rank $\r$};
        }
      \draw[thick,fill=cgray!25] (0,0) rectangle ++(2.0,0.9);
      \draw[thick] (2.2,0) rectangle ++(1.85,0.9);
      \draw[thick] (4.25,0) rectangle ++(1.7,0.9);
      \draw[thick] (6.15,0) rectangle ++(1.7,0.9);
      \draw[thick] (8.05,0) rectangle ++(1.55,0.9);
      \draw[thick] (9.8,0) rectangle ++(1.3,0.9);
      \draw[thick,fill=cdepthB] (2.2,0) rectangle ++(1.7,0.9); \node at (3.05,0.45) {type $2$};
      \draw[thick,fill=cdepthB] (4.25,0) rectangle ++(1.7,0.9); \node at (5.1,0.45) {type $2$};
      \draw[thick,fill=cdepthB] (8.05,0) rectangle ++(1.3,0.9); \node at (8.7,0.45) {type $5$};
      \draw[densely dashed,thick,ctempl] (0.12,0.12) rectangle ++(1.76,0.66); \node at (1.0,0.45) {\scriptsize placeholder};
      \draw[densely dashed,thick,ctempl] (6.21,0.12) rectangle ++(1.58,0.66); \node at (7.0,0.45) {\scriptsize placeholder};
      \draw[->] (1.0,-0.12) -- (1.0,-1.9);
      \draw[->] (7.0,-0.12) -- (4.4,-1.9);
      \draw[->] (10.45,-0.12) -- (7.25,-1.9);
      \node[anchor=west] at (9.3,-1.0) {split (R2)};
      \foreach \x in {0,1.05} { \draw[thick,fill=cgray!25] (\x,-2.9) rectangle ++(1.0,0.9); }
      \draw[very thick,cbasis] (2.3,-2.9) rectangle ++(0.925,0.9);
      \foreach \x in {3.5,4.4} { \draw[thick] (\x,-2.9) rectangle ++(0.85,0.9); }
      \draw[very thick,cbasis] (5.5,-2.9) rectangle ++(0.775,0.9);
      \foreach \x in {6.55,7.25} { \draw[thick] (\x,-2.9) rectangle ++(0.65,0.9); }
      \node[anchor=north] at (1.025,-2.98) {rank $0$};
      \node[anchor=north] at (2.76,-2.98) {rank $1$};
      \node[anchor=north] at (4.375,-2.98) {rank $2$};
      \node[anchor=north] at (5.89,-2.98) {rank $3$};
      \node[anchor=north] at (7.225,-2.98) {rank $5$};
      \node[anchor=west,align=left] at (8.35,-2.45) {free slots of depth $h+1$\\at the beginning of round $h+1$};
    \end{tikzpicture}
    \caption{One round of the procedure in the proof of the Repacking Lemma.
      Top: the free slots of depth $h$, sorted by rank (the gray slot is a reserve slot); the width of a slot indicates its capacity.
      The items of depth $h$ and the placeholders are assigned to slots of at most their own rank; a placeholder keeps a slot free for bundles of types of larger depth.
      Bottom: every slot without an item is split into two slots of depth $h+1$, and the given slots of depth $h+1$ (blue) and the new reserve slots of depth $h+1$ (none in this example) are added.}
    \label{fig:round}
  \end{figure}
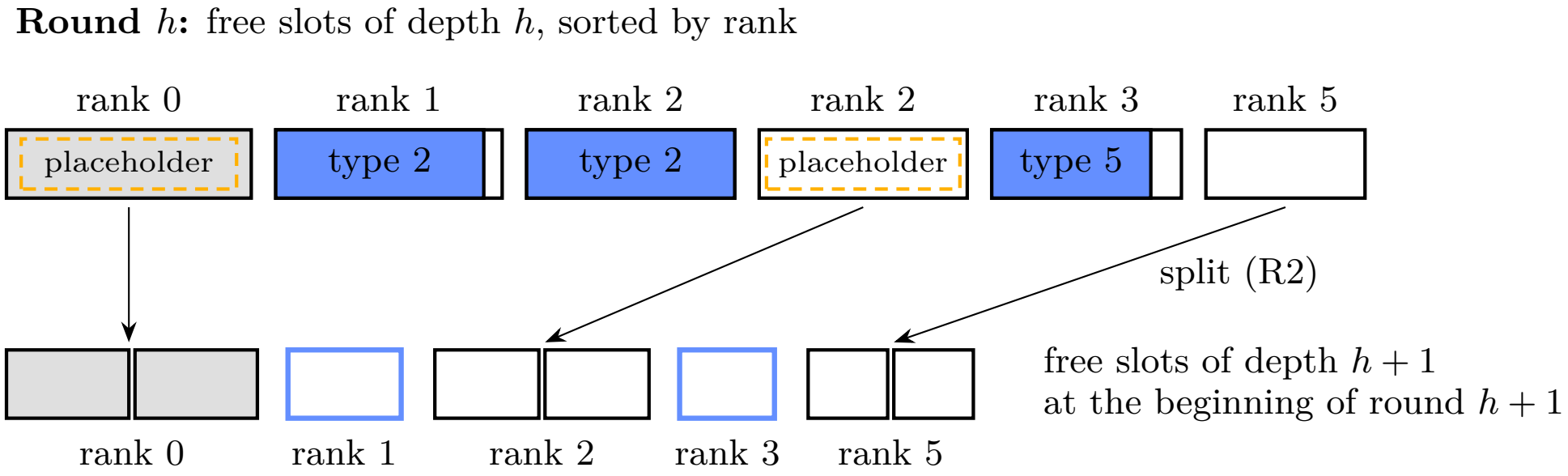

  Now assume that the invariant \eqref{eq:invariant} holds at the beginning of round $h$.
  We split the types in $I_{\geq h}$ into those of depth $h$, whose $N_i = Y^{(h)}_i$ items are placed in this round, and those of larger depth, whose $Y^{(h)}_i$ \emph{pending bundles} remain for later rounds;~see \Cref{fig:round}.
  Accordingly, for each $k \in \{0, 1, \ldots, d\}$, define
  \[
    D(k) \coloneqq \sum_{i \leq k,\; g_i = h} N_i ,
    \qquad
    P(k) \coloneqq \sum_{i \leq k,\; g_i > h} Y^{(h)}_i ,
    \qquad
    Z(k) \coloneqq \floor{\rho_h} + \ceil{P(k) - \rho_h} ,
  \]
  where $Z(k)$ is the number of slots of rank at most $k$ that we aim to keep free for the pending bundles.
  Since $\sum_{i \in I_{\geq h},\, i \leq k} Y^{(h)}_i = D(k) + P(k)$ and $D(k)$ is integer, the invariant \eqref{eq:invariant} yields
  \begin{equation}
    \label{eq:requests}
    F_h(k) \geq D(k) + Z(k) \qquad\text{for all } k \in \{0, 1, \ldots, d\} .
  \end{equation}
  Furthermore, $Z(0) = \floor{\rho_h} + \ceil{-\rho_h} = 0$, and $Z$ is non-decreasing because $P$ is non-decreasing.
  We form a set of \emph{requests} consisting of all items of depth $h$ (each with rank equal to its type) together with $Z(k) - Z(k-1)$ \emph{placeholders} of rank $k$ for each $k \in [d]$.
  For every $k \in \{0, 1, \ldots, d\}$, there are $D(k) + Z(k) \leq F_h(k)$ requests of rank at most $k$ by \eqref{eq:requests}.
  By \autoref{lem:staircase}, we can assign distinct slots of $\mathcal{F}_h$ to the requests so that every request receives a slot of at most its own rank.
  We place each item of depth $h$ into its assigned slot, which is valid by Rule~(R1), and leave all slots assigned to placeholders free; thus, after the items of depth $h$ are placed, at least $Z(k)$ slots of rank at most $k$ remain free, for every $k \in \{0, 1, \ldots, d\}$.

  If $h = H$, the procedure terminates.
  Otherwise, we split every remaining free slot into two slots of depth $h+1$ by Rule~(R2), and let $\mathcal{F}_{h+1}$ consist of these split slots together with the given slots and the $\beta_{h+1}$ reserve slots of depth $h+1$.
  For any $k \in \{0, 1, \ldots, d\}$, let $\bar{\sigma} \coloneqq \sum_{i \in I_{\geq h+1},\, i \leq k} \sigma^{(h+1)}_i$.
  Since at least $Z(k)$ slots of rank at most $k$ remain free and by the definitions of $\beta_{h+1}$ and $Z(k)$, we have
  \begin{equation}
    \label{eq:nextfree}
    F_{h+1}(k) \; \geq \; 2 Z(k) + \beta_{h+1} + \bar{\sigma} \; = \; \floor{\rho_{h+1}} + 2 \ceil{P(k) - \rho_h} + \bar{\sigma} .
  \end{equation}
  On the other hand, because $I_{\geq h+1} = \{ i \in [d] \mid g_i > h \}$, the recurrence $Y^{(h+1)}_i = 2 Y^{(h)}_i + y^{(h+1)}_i$, Condition~(\ref{item:prefix}) at depth $h+1$, and the relation $\rho_{h+1} = 2 \rho_h + w_{h+1}$ give
  \begin{align*}
    \sum_{i \in I_{\geq h+1},\, i \leq k} Y^{(h+1)}_i - \rho_{h+1}
     & = 2 P(k) + \sum_{i \in I_{\geq h+1},\, i \leq k} y^{(h+1)}_i - \rho_{h+1} \\
     & \leq 2 P(k) + \bar{\sigma} + w_{h+1} - \rho_{h+1}
    = 2 \bigl( P(k) - \rho_h \bigr) + \bar{\sigma} .
  \end{align*}
  Rounding up and using that $\bar{\sigma}$ is an integer and $\ceil{2u} \leq 2\ceil{u}$ for all $u \in \R$ yields
  \[
    \Ceil{\, \sum_{i \in I_{\geq h+1},\, i \leq k} Y^{(h+1)}_i - \rho_{h+1} } \; \leq \; 2 \ceil{P(k) - \rho_h} + \bar{\sigma} ,
  \]
  which combines with \eqref{eq:nextfree} to establish the invariant \eqref{eq:invariant} for round $h+1$.
  By induction, every round can be carried out; since every type $i \in [d]$ has depth $g_i \leq H$, all $N_i$ items of every type are placed in round $g_i$ into the given slots and the reserve slots, completing the proof.
\end{proof}

\section{Finding a Compatible Pair of Sets}
\label{sec:pair}

In this section, we show that sets $S$ and $U$ as required for an exchange exist.
We continue to use the notation of \autoref{sec:basis} and \autoref{sec:slots}: $\calN$ is the set of the $L = n - r$ nonbasis classes, and every set $S \subseteq \calN$ comes with the vectors $\vC(S) \in \R^r$ and $\vf(S) \in [0,1)^r$.
Recall that $t = n/(d+1) > \Tthr$ and that $16/t^2$ is the total size of the items that we are allowed to set aside in one exchange.
We fix the tolerances
\[
  w_h \coloneqq \frac{2}{t^2} \Bigl( \frac{7}{4} \Bigr)^{h} \qquad\text{for } h \in \{0, \ldots, H\} .
\]
These tolerances are chosen such that the items that \Cref{lem:repacking} sets aside have total size less than $16/t^2$:
\begin{equation}
  \label{eq:tolerances}
  \sum_{h=0}^{H} 2^{-h} w_h = \frac{2}{t^2} \sum_{h=0}^{H} \Bigl( \frac{7}{8} \Bigr)^{h} < \frac{16}{t^2} .
\end{equation}

\begin{lemma}[Compatible Pair]
  \label{lem:pair}
  There exist two sets $S, U \subseteq \calN$ of nonbasis classes that satisfy the conditions \eqref{cond:cell} and \eqref{cond:sum} of \autoref{lem:trade} as well as
  \begin{align}
    \Bigl\lvert \sum_{i \in I_{\geq h},\, i \leq k} \bigl( B_h ( \vf(S) - \vf(U) ) \bigr)_i \Bigr\rvert & < w_h \qquad\text{for all } h \in \{0, \ldots, H\} \text{ and } k \in [d], \text{ and} \tag{C3}\label{cond:bundles} \\
    \abs{S \symdiff U}                                                                                  & > 2(d+1) . \tag{C4}\label{cond:distance}
  \end{align}
\end{lemma}

To prove this, we assign to every set $S \subseteq \calN$ a \emph{signature} $\sig(S)$ consisting of three parts: the integer grid cell defined by $\floor{\vC(S)} \in \Z^r$ containing $\vC(S)$, the integer $\sum_{j=1}^{r} f_j(S)$, and a \emph{label} of $\vf(S)$ that describes this vector up to a small error.
The signature is designed so that any two sets with the same signature satisfy \eqref{cond:cell}, \eqref{cond:sum}, and \eqref{cond:bundles}.
We then apply a counting argument: there are $2^L$ subsets of $\calN$ but fewer distinct signatures, so by the pigeonhole principle some sets share a signature, and among those sets two must differ in many elements, yielding \eqref{cond:distance}.
The main work is to show that few signatures suffice: we bound the number of grid cells in \autoref{lem:cells} and the number of labels in \autoref{lem:labels}, while the second part takes at most $r$ values since it is an integer in $[0,r)$.

Let $S, U$ be two sets, with $\floor{\vC(S)} = \floor{\vC(U)}$ satisfying \eqref{cond:cell}.
The vectors $\vC(S)$ can have large components, so a priori many cells of the integer grid could be relevant.
The maximum-determinant property of the basis implies that this is not the case.

\begin{lemma}[Few Cells]
  \label{lem:cells}
  The set $\bigl\{ \floor{\vC(S)} \bigm| S \subseteq \calN \bigr\}$ has at most $2^r \binom{n}{r}$ elements.
\end{lemma}

\begin{proof}
  For $S \subseteq \calN$, the half-open unit cube $Q(S) \coloneqq \floor{\vC(S)} + [0,1)^r$ contains the point $\vC(S)$.
  Hence, $Q(S) \subseteq \vC(S) + [-1,1]^r$.

  Let $A \coloneqq (2\ve_1, \ldots, 2\ve_r, \vlambda_{r+1}, \ldots, \vlambda_n) \in \R^{r \times n}$.
  The \emph{zonotope} generated by $A$ is $\calZ(A) \coloneqq \{A\vy \mid \vy \in [0,1]^{n}\}$.
  Every point of $\vC(S) + [-1,1]^r$ can be written as
  \[
    \sum_{\ell \in S} \vlambda_\ell + \sum_{j=1}^{r} \zeta_j \ve_j
    = \sum_{\ell \in S} \vlambda_\ell + \sum_{j=1}^{r} \frac{\zeta_j + 1}{2} \cdot 2 \ve_j - \vone
    \qquad\text{with } \zeta_1, \ldots, \zeta_r \in [-1,1],
  \]
  and therefore lies in the translate $\calZ(A) - \vone$ of the zonotope generated by $A$.
  Thus, all cubes $Q(S)$ are contained in $\calZ(A) - \vone$.
  Two of these cubes are either identical or disjoint, and each of them has volume $1$.
  Consequently, the number of distinct cubes, which is the number of distinct vectors $\floor{\vC(S)}$, is at most $\vol(\calZ(A))$.

  Applying Shephard's volume formula~\cite[Equation~(57)]{Shephard74} with generators equal to half the columns of $A$ gives $\vol(\calZ(A)) = \sum_{I} \abs{\det(A_I)}$, where the sum is over all sets $I \subseteq [n]$ with $\abs{I} = r$ (see also~\cite{McMullen84,GoverK10}).
  The matrix $A$ arises from the matrix $M$ of \autoref{lem:basis} by multiplying the first $r$ columns by $2$.
  Hence, $\abs{\det(A_I)} = 2^{\abs{I \cap [r]}} \abs{\det(M_I)} \leq 2^r$ for every such $I$ by \autoref{lem:basis}.
  Since there are $\binom{n}{r}$ sets $I$, we obtain $\vol(\calZ(A)) \leq 2^r \binom{n}{r}$.
\end{proof}

We now construct the third part of the signature.
Its purpose is to guarantee \eqref{cond:bundles}.

\begin{lemma}[Labels]
  \label{lem:labels}
  There exist a finite set $\calL$ with $\abs{\calL} \leq (32 t^2 + 2)^r \cdot 2^{2d+1}$ and a map $\lab \colon [0,1)^r \to \calL$ such that all $\vf, \vf' \in [0,1)^r$ with $\lab(\vf) = \lab(\vf')$ satisfy
  \begin{equation}
    \label{eq:labelgoal}
    \Bigl\lvert \sum_{i \in I_{\geq h},\, i \leq k} \bigl( B_h ( \vf - \vf' ) \bigr)_i \Bigr\rvert < w_h \qquad\text{for all } h \in \{0, \ldots, H\} \text{ and } k \in [d] .
  \end{equation}
\end{lemma}
\begin{proof}
  Let $\gamma \coloneqq 1/(32 t^2)$.
  For each $\vf \in [0,1)^r$, $\lab(\vf)$ will combine two pieces of information: a grid rounding $\vu(\vf)$ whose error cancels across the basis configurations, and a compact record of the prefix sums of $B_h(\vf - \vu(\vf))$ at every depth $h$.

  Fix $\vf \in [0,1)^r$.
  A \emph{rounding} of $\vf$ is a vector $\vu \in \R^r$ with $u_j \in \{ \floor{f_j/\gamma} \gamma, \; \floor{f_j/\gamma} \gamma + \gamma \}$ for all $j \in [r]$, obtained by rounding each component down or up to a multiple of $\gamma$.
  The vector $B_h(\vf - \vu) \in \R^{I_{\geq h}}$ measures the resulting bundle error at depth $h$.

  \begin{claim}
    \label{claim:rounding}
    There exists a rounding $\vu$ of $\vf$ such that
    \[
      \norm{B_h (\vf - \vu)}_1 \leq \gamma \sqrt{r \, d_h \, 2^{h-1}} \qquad\text{for all } h \in \{0, \ldots, H\} .
    \]
  \end{claim}

  \begin{claimproof}
    We choose a rounding at random and bound its expected error; this is a standard application of the probabilistic method to vector balancing, cf.~\cite[Section~2.4]{AlonS16}.
    For $j \in [r]$, set $\theta_j \coloneqq f_j/\gamma - \floor{f_j/\gamma} \in [0,1)$, and independently round $f_j$ up with probability $\theta_j$ and down with probability $1 - \theta_j$.
    The rounding errors $\varepsilon_j \coloneqq f_j - u_j$ are then independent random variables satisfying
    \[
      \E[\varepsilon_j] = \theta_j \cdot \gamma(\theta_j - 1) + (1 - \theta_j) \cdot \gamma \theta_j = 0
      \qquad\text{and}\qquad
      \E[\varepsilon_j^2] = \gamma^2 \theta_j (1 - \theta_j) \leq \frac{\gamma^2}{4} .
    \]
    For any depth $h$ and type $i \in I_{\geq h}$, the component $(B_h(\vf - \vu))_i = \sum_{j=1}^{r} \varepsilon_j \, \bit{h}{i}(\vc_j)$ is a sum of independent mean-zero random variables.
    Since $\bit{h}{i}(\vc_j) \in \{0,1\}$, the expectation of its square satisfies
    \[
      \E\Bigl[ \bigl( B_h(\vf - \vu) \bigr)_i^2 \Bigr] = \sum_{j=1}^{r} \E[\varepsilon_j^2] \, \bit{h}{i}(\vc_j) \leq \frac{\gamma^2}{4} \sum_{j=1}^{r} \bit{h}{i}(\vc_j) .
    \]
    Summing over all types and all depths with weight $2^{-h}$ and applying \eqref{eq:bundlemass} to each of the $r$ basis configurations gives
    \[
      \E\Bigl[ \sum_{h=0}^{H} 2^{-h} \norm{B_h(\vf - \vu)}_2^2 \Bigr]
      \leq \frac{\gamma^2}{4} \sum_{j=1}^{r} \sum_{h=0}^{H} 2^{-h} \sum_{i \in I_{\geq h}} \bit{h}{i}(\vc_j)
      \leq \frac{\gamma^2}{4} \cdot 2r = \frac{r \gamma^2}{2} .
    \]
    Hence there exists a rounding $\vu$ with $\sum_{h=0}^{H} 2^{-h} \norm{B_h(\vf - \vu)}_2^2 \leq r\gamma^2/2$, which implies $\norm{B_h(\vf - \vu)}_2^2 \leq 2^{h} r \gamma^2 / 2$ for every depth $h$.
    Because $B_h(\vf - \vu)$ has $d_h$ components, the Cauchy--Schwarz inequality yields $\norm{B_h(\vf - \vu)}_1 \leq \sqrt{d_h} \, \norm{B_h(\vf - \vu)}_2 \leq \gamma \sqrt{r \, d_h \, 2^{h-1}}$.
  \end{claimproof}

  For each $\vf \in [0,1)^r$, we fix a rounding $\vu(\vf)$ satisfying \autoref{claim:rounding}.
  To record all prefix sums of the remaining error up to less than $w_h/2$, fix $\vf \in [0,1)^r$ with $\vu \coloneqq \vu(\vf)$, and for a depth $h$ abbreviate $\vz \coloneqq B_h(\vf - \vu) \in \R^{I_{\geq h}}$.
  Scanning the types in $I_{\geq h}$ in rank order, we accumulate the positive and negative parts of $\vz$ separately by defining, for $k \in \{0, 1, \ldots, d\}$,
  \[
    \alpha^+(k) \coloneqq \sum_{i \in I_{\geq h},\, i \leq k} \max\{ z_i, 0 \}
    \qquad\text{and}\qquad
    \alpha^-(k) \coloneqq \sum_{i \in I_{\geq h},\, i \leq k} \max\{ -z_i, 0 \} .
  \]
  Both functions are non-decreasing with $\alpha^+(0) = \alpha^-(0) = 0$, and the $k$-th prefix sum of $\vz$ equals $\alpha^+(k) - \alpha^-(k)$.
  Whenever $\alpha^+$ or $\alpha^-$ crosses a multiple of $w_h/2$ at a type $i \in I_{\geq h}$, we place a corresponding mark on type $i$; see \autoref{fig:marks}.
  Formally, type $i \in I_{\geq h}$ receives $\nu^+_{h,i}$ positive and $\nu^-_{h,i}$ negative \emph{marks of depth $h$}, where
  \[
    \nu^+_{h,i} \coloneqq \Floor{\frac{2\alpha^+(i)}{w_h}} - \Floor{\frac{2\alpha^+(i-1)}{w_h}}
    \qquad\text{and}\qquad
    \nu^-_{h,i} \coloneqq \Floor{\frac{2\alpha^-(i)}{w_h}} - \Floor{\frac{2\alpha^-(i-1)}{w_h}} .
  \]
  These counts are non-negative integers, and since $\alpha^{\pm}$ changes only at types in $I_{\geq h}$, they evaluate to $\sum_{i \in I_{\geq h},\, i \leq k} \nu^{\pm}_{h,i} = \floor{2\alpha^{\pm}(k)/w_h}$ for all $k \in \{0, 1, \ldots, d\}$.

  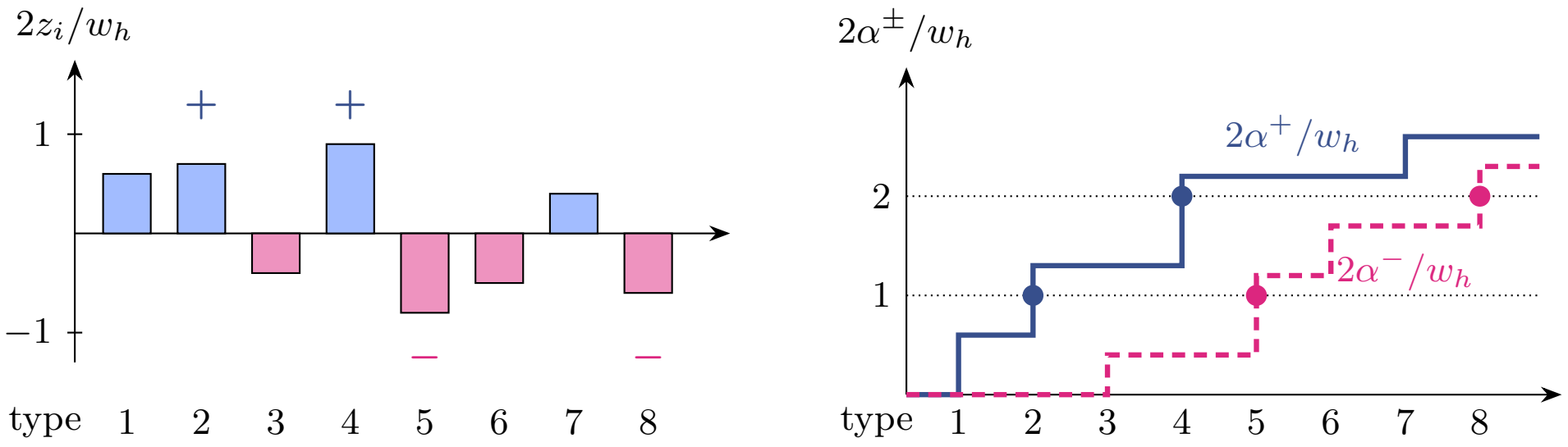
\begin{figure}[t]
    \centering
    \begin{tikzpicture}[x=0.6cm,y=0.8cm,font=\footnotesize,>=Stealth]
      \begin{scope}
        \draw[->] (0.3,0) -- (9.1,0);
        \draw[->] (0.3,-1.3) -- (0.3,1.75) node[above] {$2z_i/w_h$};
        \foreach \y in {-1,1} { \draw (0.2,\y) -- (0.4,\y); \node[left] at (0.2,\y) {$\y$}; }
        \foreach \i/\v in {1/0.6,2/0.7,4/0.9,7/0.4} { \draw[fill=cdouble!60] (\i-0.32,0) rectangle (\i+0.32,\v); }
        \foreach \i/\v in {3/-0.4,5/-0.8,6/-0.5,8/-0.6} { \draw[fill=cremove!50] (\i-0.32,0) rectangle (\i+0.32,\v); }
        \foreach \i in {2,4} { \node[cdouble!55!black] at (\i,1.3) {$\boldsymbol{+}$}; }
        \foreach \i in {5,8} { \node[cremove] at (\i,-1.25) {$\boldsymbol{-}$}; }
        \foreach \i in {1,...,8} { \node at (\i,-1.9) {$\i$}; }
        \node[anchor=east] at (0.6,-1.9) {type};
      \end{scope}
      \begin{scope}[xshift=6.7cm,yshift=-1.3cm]
        \draw[->] (0.3,0) -- (9.1,0);
        \draw[->] (0.3,0) -- (0.3,3.3) node[above] {$2\alpha^{\pm}/w_h$};
        \foreach \y in {1,2} { \draw[densely dotted] (0.3,\y) -- (8.8,\y); \node[left] at (0.3,\y) {$\y$}; }
        \draw[very thick,cdouble!55!black] (0.3,0) -- (1,0) -- (1,0.6) -- (2,0.6) -- (2,1.3) -- (4,1.3) -- (4,2.2) -- (7,2.2) -- (7,2.6) -- (8.8,2.6);
        \draw[very thick,cremove,densely dashed] (0.3,0) -- (3,0) -- (3,0.4) -- (5,0.4) -- (5,1.2) -- (6,1.2) -- (6,1.7) -- (8,1.7) -- (8,2.3) -- (8.8,2.3);
        \foreach \i/\y in {2/1,4/2} { \fill[cdouble!55!black] (\i,\y) circle (2.4pt); }
        \foreach \i/\y in {5/1,8/2} { \fill[cremove] (\i,\y) circle (2.4pt); }
        \node[cdouble!55!black,anchor=south] at (5.5,2.25) {$2\alpha^+/w_h$};
        \node[cremove,anchor=north] at (7.0,1.62) {$2\alpha^-/w_h$};
        \foreach \i in {1,...,8} { \node at (\i,-0.275) {$\i$}; }
        \node[anchor=east] at (0.6,-0.275) {type};
      \end{scope}
    \end{tikzpicture}
    \caption{Marks for one depth.
      Left: the components of an error vector $\vz$ for eight types, in units of $w_h/2$.
      Right: the accumulated positive and negative parts $\alpha^+$ and $\alpha^-$.
      Whenever one of them passes a multiple of $w_h/2$ (dots), the current type receives a mark; here, the types $2$ and $4$ receive a positive mark and the types $5$ and $8$ a negative one.
      The marks determine every prefix sum of $\vz$ up to an error of less than $w_h/2$: for instance, up to type $6$ there are two positive marks and one negative mark, and the prefix sum is $w_h/4 \approx (2-1)w_h/2$.}
    \label{fig:marks}
  \end{figure}

  \begin{claim}
    \label{claim:marks}
    For every depth $h$ and every $k \in [d]$, the $k$-th prefix sum of $B_h(\vf - \vu)$ differs from $\frac{w_h}{2} \sum_{i \in I_{\geq h},\, i \leq k} \bigl( \nu^+_{h,i} - \nu^-_{h,i} \bigr)$ by less than $w_h/2$.
  \end{claim}

  \begin{claimproof}
    For either sign, the definition of the marks gives
    \[
      0 \leq \alpha^{\pm}(k) - \frac{w_h}{2} \sum_{i \in I_{\geq h},\, i \leq k} \nu^{\pm}_{h,i}
      = \alpha^{\pm}(k) - \frac{w_h}{2} \Floor{\frac{2\alpha^{\pm}(k)}{w_h}} < \frac{w_h}{2} .
    \]
    The error in the prefix sum is the difference of these two residuals and therefore has absolute value less than $w_h/2$.
  \end{claimproof}

  We now define the label of $\vf$ as the pair
  \[
    \lab(\vf) \coloneqq \Bigl( \vu(\vf), \; \bigl( \nu^+_{h,i}, \nu^-_{h,i} \bigr)_{h \in \{0, \ldots, H\},\, i \in I_{\geq h}} \Bigr) .
  \]
  To check \eqref{eq:labelgoal}, let $\vf, \vf' \in [0,1)^r$ satisfy $\lab(\vf) = \lab(\vf')$, and write $\vu \coloneqq \vu(\vf) = \vu(\vf')$.
  For any depth $h$ and $k \in [d]$, the identity $B_h(\vf - \vf') = B_h(\vf - \vu) - B_h(\vf' - \vu)$ expresses the $k$-th prefix sum of $B_h(\vf - \vf')$ as the difference of the $k$-th prefix sums of $B_h(\vf - \vu)$ and $B_h(\vf' - \vu)$.
  Since $\vf$ and $\vf'$ share the same marks, \autoref{claim:marks} shows that both prefix sums lie within $w_h/2$ of the same value, so their difference has absolute value less than $w_h$.

  It remains to show that there exist at most $\abs{\calL} \leq (32 t^2 + 2)^r \cdot 2^{2d+1}$ labels.
  Every coordinate of $\vu(\vf)$ takes one of the at most $\ceil{1/\gamma} + 1 \leq 32 t^2 + 2$ values, leaving at most $(32 t^2 + 2)^r$ possibilities for the first component of $\lab(\vf)$.
  To bound the number of possibilities for the marks, fix $\vf$ and a depth $h$, and let $\vu = \vu(\vf)$, $\vz$, and $\alpha^{\pm}$ be as above.
  The total number of marks of depth $h$ satisfies
  \[
    \sum_{i \in I_{\geq h}} \bigl( \nu^+_{h,i} + \nu^-_{h,i} \bigr)
    = \Floor{\frac{2\alpha^+(d)}{w_h}} + \Floor{\frac{2\alpha^-(d)}{w_h}}
    \leq \frac{2(\alpha^+(d) + \alpha^-(d))}{w_h}
    = \frac{2 \norm{B_h(\vf - \vu)}_1}{w_h} .
  \]
  Using \autoref{claim:rounding}, $d_h = \abs{I_{\geq h}} \leq d$, $w_h = \frac{2}{t^2}(\frac{7}{4})^h$, and $\gamma = 1/(32 t^2)$, we obtain
  \[
    \sum_{i \in I_{\geq h}} \bigl( \nu^+_{h,i} + \nu^-_{h,i} \bigr)
    \leq \frac{2 \gamma \sqrt{r \, d \, 2^{h-1}}}{w_h}
    = \frac{\sqrt{r d}}{32 \sqrt{2}} \cdot \xi^{h}
    \qquad\text{with } \xi \coloneqq \frac{4 \sqrt{2}}{7} < 0.8082 .
  \]
  Assigning a charge of $h + 3$ units to each mark of depth $h$ and using $\sum_{h \geq 0} (h+3) \xi^h = \frac{3 - 2\xi}{(1-\xi)^2} < 38$, we find that the total charge of all marks is at most
  \begin{equation}
    \label{eq:charge}
    \sum_{h=0}^{H} (h+3) \cdot \frac{\sqrt{r d}}{32 \sqrt{2}} \cdot \xi^{h}
    < \frac{38}{32 \sqrt{2}} \sqrt{r d}
    < 0.84 \sqrt{(d+1) d}
    < d + 1 ,
  \end{equation}
  and because this total charge is an integer, it is at most $d$.

  We encode the marks of $\vf$ as a binary string by visiting the types $i = 1, \ldots, d$ in order.
  For each mark of type $i$ (listed in a fixed order), we write a block consisting of a $1$, one bit for its sign, $h$ zeros for its depth $h$, and a terminating $1$; after all marks of type $i$, we write a single $0$.
  Each mark of depth $h$ uses $h + 3$ bits and each type uses one separator bit, so by \eqref{eq:charge} the resulting string has length at most $2d$.
  Moreover, the marks are uniquely recoverable from left to right: a block starting with $0$ advances to the next type, whereas a block starting with $1$ specifies a mark of the current type whose sign is the next bit and whose depth is the number of zeros preceding the next $1$.
  The number of possible mark arrays is therefore at most the number of binary strings of length at most $2d$, which is less than $2^{2d+1}$.
  Combining both components yields $\abs{\calL} \leq (32 t^2 + 2)^r \cdot 2^{2d+1}$.
\end{proof}

\subsection{Proof of the Compatible Pair Lemma}

\begin{proof}[Proof of \autoref{lem:pair}]
  For every $S \subseteq \calN$, we define the signature
  \[
    \sig(S) \coloneqq \Bigl( \floor{\vC(S)}, \; \sum_{j=1}^{r} f_j(S), \; \lab(\vf(S)) \Bigr) ,
  \]
  where $\lab$ is the map of \autoref{lem:labels}.

  By \eqref{eq:trade}, the second component of $\sig(S)$ is the last coordinate of the difference of two integer vectors.
  Since each $f_j(S)$ lies in $[0,1)$, this component belongs to $\{0,\ldots,r-1\}$.
  By \autoref{lem:cells} and \autoref{lem:labels}, the number $K$ of distinct signatures satisfies
  \begin{align}
    \label{eq:nb-signatures1}
    K \leq 2^r \binom{n}{r} \cdot r \cdot (32 t^2 + 2)^r \cdot 2^{2d+1} .
  \end{align}
  We simplify this bound.
  We have $r \leq d+1 \leq n/2$ and therefore, by the monotonicity of the binomial coefficients,
  \[
    \binom{n}{r} \leq \binom{n}{d+1} \leq \Bigl( \frac{e n}{d+1} \Bigr)^{d+1} = (e t)^{d+1} .
  \]
  Bounding $r$ by $d+1$ in the other factors of \Cref{eq:nb-signatures1}, we obtain
  \begin{equation}
    \label{eq:signatures}
    K \leq \frac{d+1}{2} \cdot \bigl( 8 e t \, (32 t^2 + 2) \bigr)^{d+1} .
  \end{equation}

  There are $2^L$ sets $S \subseteq \calN$.
  Hence, by the pigeonhole principle, there is a family $\calG$ of at least $2^L/K$ sets that all have the same signature.
  \begin{claim}\label{claim:pigeon}
    We have $\displaystyle \frac{2^L}{K} > \sum_{i=0}^{d+1} \binom{L}{i}$.
  \end{claim}

  \begin{claimproof}
    The sum in the claim is at most \mbox{$(e L/(d+1))^{d+1}$}, which is at most \mbox{$(e t)^{d+1}$} because $L \leq n$.
    Together with \eqref{eq:signatures} and $2^L \geq 2^{n - (d+1)} = (2^t/2)^{d+1}$, we see that the claim is implied by
    \[
      2^{t (d+1)} > \frac{d+1}{2} \cdot \bigl( 16 e^2 t^2 (32 t^2 + 2) \bigr)^{d+1} .
    \]
    For every positive integer $D$, the binomial theorem yields $(5/4)^{D} \geq 1 + D/4 + D(D-1)/32 \geq D/2$, where the last inequality is equivalent to $D^2 - 9D + 32 \geq 0$ and therefore holds. Applying this with $D = d+1$, we see that it suffices to show that
    \begin{equation}
      \label{eq:final}
      2^t > 20 e^2 t^2 (32 t^2 + 2) .
    \end{equation}
    For $t \geq \Tthr$, the right-hand side of \eqref{eq:final} is at most $20 e^2 (32 + 2/\Tthr^2) \, t^4 < 4730 \, t^4$.
    Moreover, $2^{33} = 8\,589\,934\,592 > 5\,609\,406\,330 = 4730 \cdot 33^4$, and the function $t \mapsto 2^t / t^4$ is increasing for $t \geq 6$, as the derivative $\ln 2 - 4/t$ of its natural logarithm is positive there.
    Hence, $2^t > 4730 \, t^4$ for all $t \geq \Tthr$, which proves \eqref{eq:final} and hence the claim.
  \end{claimproof}

  Combining \autoref{claim:pigeon} with Kleitman's theorem (\autoref{prop:kleitman}), applied with $d+1$ in the role of $k$, shows that $\calG$ contains two sets $S$ and $U$ with $\abs{S \symdiff U} > 2(d+1)$; the theorem is applicable since $L = n - r \geq n - (d+1) > 32 (d+1) > 2(d+1)$.
  These two sets satisfy \eqref{cond:distance}, and since they have the same signature, $\floor{C_j(S)} = \floor{C_j(U)}$ and thus $\abs{C_j(S) - C_j(U)} < 1$ for all $j \in [r]$, which is \eqref{cond:cell}.
  Condition \eqref{cond:sum} holds since the second parts of the signatures agree, and \eqref{cond:bundles} holds by \autoref{lem:labels} since the third parts agree.
\end{proof}

\begin{remark}
  \label{rem:kleitman}
  Kleitman's theorem is used only to obtain a small constant; it can be replaced by an elementary argument.
  Fix a set $S \in \calG$.
  The number of sets $U \subseteq \calN$ with $\abs{S \symdiff U} \leq 2(d+1)$ is
  \[
    \sum_{i=0}^{2(d+1)} \binom{L}{i} \leq \Bigl( \frac{e L}{2(d+1)} \Bigr)^{2(d+1)} \leq \Bigl( \frac{e t}{2} \Bigr)^{2(d+1)} .
  \]
  Hence, if $2^L/K > (e t/2)^{2(d+1)}$, then $\calG$ contains a set $U$ with $\abs{S \symdiff U} > 2(d+1)$.
  The same calculation as in the proof above shows that this condition is implied by $2^t > 5 e^3 t^3 (32 t^2 + 2)$.
  This inequality holds for all $t \geq 38$: the right-hand side is then at most $5 e^3 (32 + 2/38^2) \, t^5 < 3214 \, t^5$, we have $2^{38} = 274\,877\,906\,944 > 254\,661\,829\,952 = 3214 \cdot 38^5$, and the function $t \mapsto 2^t/t^5$ is increasing for $t \geq 8$.
  Thus, without Kleitman's theorem, the proof yields \autoref{lem:pair} and \autoref{lem:exchange} for $n > 38(d+1)$.
  Since $16/38^2 + 32/38 < 1$, the argument of \autoref{sec:exchange} then gives \autoref{thm:main} with $39(d+1)$ instead of $33(d+1)+1$ distinct configurations.
\end{remark}
\section{Putting It All Together}
\label{sec:together}

We now combine the exchange of \autoref{sec:basis}, the Repacking Lemma of \autoref{sec:slots}, and the Compatible Pair Lemma of \autoref{sec:pair} to prove \autoref{lem:exchange}, which we restate for convenience.

\exchangelemma*

\begin{proof}
  We use the notation of \cref{sec:basis,sec:slots,sec:pair}.
  Let $S, U \subseteq \calN$ be the two sets of nonbasis classes provided by \autoref{lem:pair}; they satisfy \eqref{cond:cell}, \eqref{cond:sum}, \eqref{cond:bundles}, and \eqref{cond:distance}.
  We will perform an exchange that eliminates all classes in $S \setminus U$ at the cost of repacking one template bin for each basis class in $J^- \coloneqq \{ j \in [r] \mid f_j(S) < f_j(U) \}$.
  To ensure that this reduces the number of distinct configurations sufficiently, consider also the opposite set $J^+ \coloneqq \{ j \in [r] \mid f_j(S) > f_j(U) \}$.
  Since $J^-$ and $J^+$ are disjoint subsets of $[r]$, we have $\abs{J^-} + \abs{J^+} \leq r \leq d+1$.
  Combined with \eqref{cond:distance}, this gives
  \[
    \bigl( \abs{S \setminus U} - \abs{J^-} \bigr) + \bigl( \abs{U \setminus S} - \abs{J^+} \bigr)
    = \abs{S \symdiff U} - \abs{J^-} - \abs{J^+}
    > 2(d+1) - (d+1) = d+1 ,
  \]
  so at least one of the two summands on the left-hand side exceeds $(d+1)/2$.
  Because all four conditions \eqref{cond:cell}, \eqref{cond:sum}, \eqref{cond:bundles}, and \eqref{cond:distance} are symmetric in $S$ and $U$, we may swap $S$ and $U$ if necessary so that
  \begin{align}
    \label{eq:removed-size}
    \abs{S \setminus U} - \abs{J^-} > (d+1)/2.
  \end{align}
  Now set $\vdelta \coloneqq \vf(S) - \vf(U)$, $\vE \coloneqq \sum_{j=1}^{r} \delta_j \vc_j$, and $J \coloneqq \{ j \in [r] \mid \delta_j < 0 \} = J^-$ as in \autoref{lem:trade}.
  By \autoref{lem:trade}, there is a packing $x'$ of $\va - \vE$ into $m$ bins that uses only configurations of the classes in $[n] \setminus (S \setminus U)$ and contains at least one bin of class $j$ for every $j \in J$.
  As at the end of \autoref{sec:basis}, we select one bin of class $j$ for every $j \in J$ as a template bin.
  Together, these template bins contain the items counted by $\vq = \sum_{j \in J} \vc_j$, while the remaining $m - \abs{J}$ bins of $x'$ (which we leave untouched) contain the items counted by $\va - \vE - \vq$.
  Our goal is to replace the contents of the template bins with the items counted by $\vq + \vE$, setting aside at most $16/t^2$ total item size.

  To prepare for repacking, we empty all template bins.
  By \eqref{eq:bundlesize}, the template bin of class $j \in J$ can be subdivided into slots (one slot of depth $h$ and rank $i$ for each bundle of depth $h$ and type $i$ of $\vc_j$) whose capacities sum to $\vs\tp \vc_j \leq 1$.
  Across all template bins, this provides
  \[
    \sigma^{(h)}_i \coloneqq \sum_{j \in J} \bit{h}{i}(\vc_j)
  \]
  slots of depth $h$ and rank $i$ for every $h \in \{0, \ldots, H\}$ and $i \in I_{\geq h}$, where $I_{\geq h}$ consists of the item types of depth at least $h$.
  By \eqref{eq:target}, the items counted by $\vq + \vE$ correspond to a combination of the basis configurations; for each $h \in \{0, \ldots, H\}$ and $i \in I_{\geq h}$, we define the number of bundles of depth $h$ and type $i$ in this combination as
  \[
    y^{(h)}_i \coloneqq \sigma^{(h)}_i + (B_h \vdelta)_i
    = \sum_{j \in J} (1 + \delta_j) \, \bit{h}{i}(\vc_j) + \sum_{j \in [r] \setminus J} \delta_j \, \bit{h}{i}(\vc_j) .
  \]
  Each $y^{(h)}_i$ is non-negative, since $1 + \delta_j > 0$ for $j \in J$ and $\delta_j \geq 0$ for $j \in [r] \setminus J$.

  We next verify the two hypotheses of \autoref{lem:repacking} for $\sigma^{(h)}_i$, $y^{(h)}_i$, and the tolerances $w_h$ from \autoref{sec:pair}.
  For Condition~(\ref{item:integral}) and any $i \in [d]$, applying \eqref{eq:bits} to each $\vc_j$ with $j \in J$ and \eqref{eq:bundlesum} with $\vkappa = \vdelta$ yields
  \[
    N_i = \sum_{h=0}^{g_i} 2^{g_i - h} \, y^{(h)}_i
    = \sum_{j \in J} (\vc_j)_i + \sum_{j=1}^{r} \delta_j \, (\vc_j)_i
    = q_i + E_i ,
  \]
  which is an integer by \autoref{lem:trade}.
  For Condition~(\ref{item:prefix}), every $h \in \{0, \ldots, H\}$ and $k \in [d]$ satisfy
  \[
    \sum_{i \in I_{\geq h},\, i \leq k} y^{(h)}_i - \sum_{i \in I_{\geq h},\, i \leq k} \sigma^{(h)}_i
    = \sum_{i \in I_{\geq h},\, i \leq k} (B_h \vdelta)_i
    < w_h
  \]
  by \eqref{cond:bundles}, since $\vdelta = \vf(S) - \vf(U)$.
  Hence \autoref{lem:repacking} applies: the $q_i + E_i$ items of every type $i \in [d]$ can be placed into the slots of the template bins according to rules~(R1) and~(R2), except for a set of items of total size at most $\sum_{h=0}^{H} 2^{-h} w_h < 16/t^2$ by \eqref{eq:tolerances}, which we set aside.
  By \autoref{obs:capacity}, the items placed into the slots originating from any single template bin have total size at most $1$, so every template bin receives a feasible content; any template bins that remain empty are discarded.

  Combining the $m - \abs{J}$ untouched bins with the repacked template bins yields a packing $\hat{x}$ into at most $m$ bins.
  Writing $\vect{a}^{\circ} \in \Z_{\geq 0}^d$ for the vector of items set aside, $\hat{x}$ covers
  \[
    \va' \coloneqq (\va - \vE - \vq) + (\vq + \vE) - \vect{a}^{\circ} = \va - \vect{a}^{\circ} ,
  \]
  which satisfies $\va' \leq \va$ and $\vs\tp(\va - \va') = \vs\tp \vect{a}^{\circ} \leq 16/t^2$.
  Finally, the untouched bins use only configurations of the classes in $[n] \setminus (S \setminus U)$, and the repacked template bins use at most $\abs{J}$ further configurations.
  By our choice of $J = J^{-}$ (see \Cref{eq:removed-size}), $\hat{x}$ uses at most $n - \abs{S \setminus U} + \abs{J} < n - (d+1)/2$ distinct configurations.
\end{proof}

With \autoref{lem:exchange} established, the proof of \autoref{thm:main} given in \autoref{sec:exchange} is complete.

\section*{Declaration of Generative AI Use}

The authors worked together with GPT Astra to develop the proof of the main theorem.
GPT Astra found a proof with leading constant $20$ in the linear support bound.
To simplify the presentation, the authors chose an argument that increases this constant to $33$.
Afterwards, the authors improved the proof and the presentation of the paper with the help of ChatGPT, Gemini, and Claude.
The authors take full responsibility for the entire content.

\bibliography{src}

@article{AlievDEOW18,
  author  = {Iskander Aliev and Jes{\'u}s A. De Loera and Friedrich Eisenbrand and Timm Oertel and Robert Weismantel},
  title   = {The Support of Integer Optimal Solutions},
  journal = {SIAM Journal on Optimization},
  volume  = {28},
  number  = {3},
  pages   = {2152--2157},
  year    = {2018},
  doi     = {10.1137/17M1162792}
}

@book{AlonS16,
  author    = {Noga Alon and Joel H. Spencer},
  title     = {The Probabilistic Method},
  edition   = {4th},
  series    = {Wiley Series in Discrete Mathematics and Optimization},
  publisher = {Wiley},
  year      = {2016},
  isbn      = {978-1-119-06195-3}
}

@article{GoreinovTZ97,
  author  = {Sergei A. Goreinov and Eugene E. Tyrtyshnikov and Nikolai L. Zamarashkin},
  title   = {A theory of pseudoskeleton approximations},
  journal = {Linear Algebra and its Applications},
  volume  = {261},
  number  = {1--3},
  pages   = {1--21},
  year    = {1997},
  doi     = {10.1016/S0024-3795(96)00301-1}
}

@article{CoffmanGJ87,
  author  = {Coffman, Jr., Edward G. and Michael R. Garey and David S. Johnson},
  title   = {Bin packing with divisible item sizes},
  journal = {Journal of Complexity},
  volume  = {3},
  number  = {4},
  pages   = {406--428},
  year    = {1987},
  doi     = {10.1016/0885-064X(87)90009-4}
}

@article{DelormeIM16,
  author  = {Maxence Delorme and Manuel Iori and Silvano Martello},
  title   = {Bin packing and cutting stock problems: Mathematical models and exact algorithms},
  journal = {European Journal of Operational Research},
  volume  = {255},
  number  = {1},
  pages   = {1--20},
  year    = {2016},
  doi     = {10.1016/j.ejor.2016.04.030}
}

@misc{DoronArad26,
  author        = {Ilan Doron-Arad},
  title         = {Additive {$\Omega(\log^* \mathrm{OPT})$} Gap for Bin Packing with Three Items per Bin},
  year          = {2026},
  eprint        = {2611.09447},
  archiveprefix = {arXiv}
}

@article{EisenbrandPR13,
  author  = {Friedrich Eisenbrand and D{\"o}m{\"o}t{\"o}r P{\'a}lv{\"o}lgyi and Thomas Rothvoss},
  title   = {Bin Packing via Discrepancy of Permutations},
  journal = {ACM Transactions on Algorithms},
  volume  = {9},
  number  = {3},
  pages   = {24:1--24:15},
  year    = {2013},
  doi     = {10.1145/2483699.2483704}
}

@article{EisenbrandS06,
  author  = {Friedrich Eisenbrand and Gennady Shmonin},
  title   = {Carath{\'e}odory bounds for integer cones},
  journal = {Operations Research Letters},
  volume  = {34},
  number  = {5},
  pages   = {564--568},
  year    = {2006},
  doi     = {10.1016/j.orl.2005.09.008}
}

@article{Frankl17,
  author  = {Peter Frankl},
  title   = {A Stability Result for Families with Fixed Diameter},
  journal = {Combinatorics, Probability and Computing},
  volume  = {26},
  number  = {4},
  pages   = {506--516},
  year    = {2017},
  doi     = {10.1017/S0963548316000456}
}

@article{GilmoreG61,
  author  = {Paul C. Gilmore and Ralph E. Gomory},
  title   = {A Linear Programming Approach to the Cutting-Stock Problem},
  journal = {Operations Research},
  volume  = {9},
  number  = {6},
  pages   = {849--859},
  year    = {1961},
  doi     = {10.1287/opre.9.6.849}
}

@article{GoemansR20,
  author  = {Michel X. Goemans and Thomas Rothvoss},
  title   = {Polynomiality for Bin Packing with a Constant Number of Item Types},
  journal = {Journal of the ACM},
  volume  = {67},
  number  = {6},
  pages   = {38:1--38:21},
  year    = {2020},
  doi     = {10.1145/3421750}
}

@article{GoverK10,
  author  = {Eugene Gover and Nishan Krikorian},
  title   = {Determinants and the volumes of parallelotopes and zonotopes},
  journal = {Linear Algebra and its Applications},
  volume  = {433},
  number  = {1},
  pages   = {28--40},
  year    = {2010},
  doi     = {10.1016/j.laa.2010.01.031}
}

@inproceedings{HobergR17,
  author    = {Rebecca Hoberg and Thomas Rothvoss},
  title     = {A Logarithmic Additive Integrality Gap for Bin Packing},
  booktitle = {28th Annual {ACM-SIAM} Symposium on Discrete Algorithms, {SODA} 2017},
  pages     = {2616--2625},
  publisher = {{SIAM}},
  year      = {2017},
  doi       = {10.1137/1.9781611974782.172}
}

@article{HuangKP20,
  author  = {Hao Huang and Oleksiy Klurman and Cosmin Pohoata},
  title   = {On subsets of the hypercube with prescribed {H}amming distances},
  journal = {Journal of Combinatorial Theory, Series A},
  volume  = {171},
  pages   = {105156},
  year    = {2020},
  doi     = {10.1016/j.jcta.2019.105156}
}

@article{JansenK20,
  author  = {Klaus Jansen and Kim-Manuel Klein},
  title   = {About the Structure of the Integer Cone and Its Application to Bin Packing},
  journal = {Mathematics of Operations Research},
  volume  = {45},
  number  = {4},
  pages   = {1498--1511},
  year    = {2020},
  doi     = {10.1287/moor.2019.1040}
}

@inproceedings{JansenOP26,
  author    = {Klaus Jansen and Felix Ohnesorge and Lis Pirotton},
  title     = {A Tight Double-Exponential Lower Bound for High-Multiplicity Bin Packing},
  booktitle = {53rd International Colloquium on Automata, Languages, and Programming, {ICALP} 2026},
  series    = {LIPIcs},
  volume    = {374},
  pages     = {116:1--116:20},
  publisher = {Schloss Dagstuhl -- Leibniz-Zentrum f{\"u}r Informatik},
  year      = {2026},
  doi       = {10.4230/LIPIcs.ICALP.2026.116}
}

@misc{JansenOS26,
  author        = {Klaus Jansen and Felix Ohnesorge and Bj{\"o}rn Schumacher},
  title         = {A Constructive {FPT} Algorithm for Integer Cone Optimization with Convex Costs},
  year          = {2026},
  eprint        = {2609.31328},
  archiveprefix = {arXiv},
  note          = {Version~5}
}

@inproceedings{JansenPT25,
  author    = {Klaus Jansen and Lis Pirotton and Malte Tutas},
  title     = {The Support of Bin Packing Is Exponential},
  booktitle = {33rd Annual European Symposium on Algorithms, {ESA} 2025},
  series    = {LIPIcs},
  volume    = {351},
  pages     = {48:1--48:16},
  publisher = {Schloss Dagstuhl -- Leibniz-Zentrum f{\"u}r Informatik},
  year      = {2025},
  doi       = {10.4230/LIPIcs.ESA.2025.48}
}

@article{JansenS11,
  author  = {Klaus Jansen and Roberto Solis-Oba},
  title   = {A Polynomial Time {OPT} + 1 Algorithm for the Cutting Stock Problem with a Constant Number of Object Lengths},
  journal = {Mathematics of Operations Research},
  volume  = {36},
  number  = {4},
  pages   = {743--753},
  year    = {2011},
  doi     = {10.1287/moor.1110.0515}
}

@inproceedings{KarmarkarK82,
  author    = {Narendra Karmarkar and Richard M. Karp},
  title     = {An Efficient Approximation Scheme for the One-Dimensional Bin-Packing Problem},
  booktitle = {23rd Annual Symposium on Foundations of Computer Science, {FOCS} 1982},
  pages     = {312--320},
  publisher = {{IEEE} Computer Society},
  year      = {1982},
  doi       = {10.1109/SFCS.1982.61}
}

@article{Kleitman66,
  author  = {Daniel J. Kleitman},
  title   = {On a combinatorial conjecture of {E}rd{\H{o}}s},
  journal = {Journal of Combinatorial Theory},
  volume  = {1},
  number  = {2},
  pages   = {209--214},
  year    = {1966},
  doi     = {10.1016/S0021-9800(66)80027-3}
}

@misc{KoanaK26,
  author        = {Tomohiro Koana and Soh Kumabe},
  title         = {High-Multiplicity Bin Packing is {FPT}},
  year          = {2026},
  eprint        = {2609.16923},
  archiveprefix = {arXiv}
}

@inproceedings{KowalikLMPS24,
  author    = {{\L}ukasz Kowalik and Alexandra Lassota and Konrad Majewski and Micha{\l} Pilipczuk and Marek Soko{\l}owski},
  title     = {Detecting Points in Integer Cones of Polytopes is Double-Exponentially Hard},
  booktitle = {2024 Symposium on Simplicity in Algorithms, {SOSA} 2024},
  pages     = {279--285},
  publisher = {{SIAM}},
  year      = {2024},
  doi       = {10.1137/1.9781611977936.25}
}

@article{McMullen84,
  author  = {Peter McMullen},
  title   = {Volumes of Projections of unit Cubes},
  journal = {Bulletin of the London Mathematical Society},
  volume  = {16},
  number  = {3},
  pages   = {278--280},
  year    = {1984},
  doi     = {10.1112/blms/16.3.278}
}

@article{Shephard74,
  author  = {Geoffrey C. Shephard},
  title   = {Combinatorial Properties of Associated Zonotopes},
  journal = {Canadian Journal of Mathematics},
  volume  = {26},
  number  = {2},
  pages   = {302--321},
  year    = {1974},
  doi     = {10.4153/CJM-1974-032-5}
}

\end{document}